\documentclass[aps, prd, onecolumn, tightenlines, notitlepage, superscriptaddress, nofootinbib, preprintnumbers, floatfix,showkeys,11pt,altaffilletter]{revtex4-2}

\usepackage{upgreek}

\usepackage[official]{eurosym}
\usepackage[normalem]{ulem}
\usepackage{amstext}
\usepackage{graphicx}
\graphicspath{{figures}}
\usepackage{url}
\usepackage{color}
\usepackage{ulem}
\usepackage[version=4]{mhchem}
\usepackage[utf8]{inputenc}
\usepackage{fontawesome}
\usepackage{yfonts}
\usepackage{slashed}

\pdfoutput=1
\usepackage{textcomp}
\usepackage{comment}
\usepackage{yfonts}
\usepackage{epsfig,amsfonts,mathrsfs,graphicx,color,slashed,multirow}
\usepackage{latexsym,graphicx,slashed,color,enumerate,url,cancel,gensymb}
\usepackage{textcomp}

\usepackage[x11names]{xcolor}
\usepackage[colorlinks,pdfstartview=FitV,breaklinks=true]{hyperref}
\usepackage{booktabs}
\usepackage{adjustbox}
\usepackage{textgreek} 
\usepackage{booktabs} 
\usepackage{float}

\usepackage{lmodern}
\usepackage{ae,aecompl}
\usepackage{appendix}
\usepackage{orcidlink}
\usepackage{nccmath} 
\usepackage{textcomp}
\allowdisplaybreaks 


\definecolor{vdrgreen}{rgb}{0.0, 0.6, 0.0}

\definecolor{byzantium}{rgb}{0.44, 0.16, 0.39}

\makeatletter
    \newcommand{\colorboxed}[3][white]{\fcolorbox{#2}{#1}{\m@th$\displaystyle#3$}}
\makeatother

\AtBeginDocument{\hypersetup{citecolor=byzantium,linkcolor=byzantium,urlcolor=byzantium}}
\usepackage{appendix}

\begin{document}

\title{Global fit analysis of neutrino oscillations in the JUNO era
}

\author{M. Beccaria}
\email{martina.beccaria@gssi.it}
\affiliation{Gran Sasso Science Institute, Viale F. Crispi 7, L’Aquila, 67100, Italy}
\affiliation{Istituto Nazionale di Fisica Nucleare (INFN), Laboratori Nazionali del Gran Sasso, via G. Acitelli 22, Assergi, 67100, Italy}

\author{D. V. Forero}\email{dvanegas@udemedellin.edu.co}
\affiliation{Universidad de Medell\'{i}n, Instituto de Ciencias B\'{a}sicas,
Carrera 87 N° 30 - 65, Medell\'{i}n, Colombia}

\author{P. Mart\'{i}nez-Mirav\'e }
\email{pablo.mirave@nbi.ku.dk}
\affiliation{Niels Bohr International Academy and DARK, Niels Bohr Institute, University of Copenhagen, Blegdamsvej 17, 2100, Copenhagen,
Denmark}

\author{C. A. Ternes}
\email{christoph.ternes@gssi.it}
\affiliation{Gran Sasso Science Institute, Viale F. Crispi 7, L’Aquila, 67100, Italy}
\affiliation{Istituto Nazionale di Fisica Nucleare (INFN), Laboratori Nazionali del Gran Sasso, via G. Acitelli 22, Assergi, 67100, Italy}

\author{M. Tórtola}
\email{mariam@ific.uv.es}
\affiliation{Instituto de Física Corpuscular, CSIC-Universitat de València, C/Catedrático José Beltrán 2, Paterna 46980, Spain}
\affiliation{Departament de Física Teòrica, Universitat de València,
C/ Dr. Moliner 50, Burjassot 46100, Spain}

\author{J. W. F. Valle}
\email{jose.valle@ific.uv.es}
\affiliation{Instituto de Física Corpuscular, CSIC-Universitat de València, C/Catedrático José Beltrán 2, Paterna 46980, Spain}

\begin{abstract}
\vskip .5cm
We present a three-flavour global fit to neutrino oscillation data, updated as of December 2026. The solar analysis uses an updated state-of-the-art solar model. We include new reactor results from SNO+ and JUNO, with JUNO now giving most of the fit's sensitivity to $\Delta m^2_{21}$ and $\theta_{12}$, as well as the final data releases of Daya Bay and RENO. We also update the long-baseline analyses of T2K, NOvA and MINOS, and include recent atmospheric data from IceCube DeepCore and Super-Kamiokande.
We obtain improved determinations of $\Delta m^2_{21}$, $\theta_{12}$, $\theta_{13}$ and $|\Delta m^2_{31}|$. The data favour the second octant of $\theta_{23}$, with the first octant disfavoured at only slightly above $1\sigma$ ($2\sigma$) for normal (inverted) ordering. The CP phase has its best fit at $\delta = 1.08\pi$ ($1.54\pi$) for normal (inverted) ordering. Normal mass ordering is favoured over inverted ordering with $\Delta\chi^2 = 14.1$, a nominal $3.8\sigma$. Adding JUNO data significantly strengthens this preference, because the determinations of the atmospheric mass splitting agree better for normal ordering.
\end{abstract}

\maketitle

\section{Introduction}

Over several decades, neutrinos of different flavours from both natural and artificial sources have been observed over a wide range of baselines and energies. Their flavour oscillations are well described within the minimal three-neutrino framework by six parameters. Three mixing angles, $\theta_{12}$, $\theta_{13}$ and $\theta_{23}$, and the Dirac CP phase $\delta$ parametrize the leptonic mixing matrix. The two independent mass-squared differences are $\Delta m^2_{21}$ and $\Delta m^2_{31}$, with $\Delta m^2_{ij} \equiv m_i^2 - m_j^2$. Because the sign of $\Delta m^2_{31}$ is still undetermined, two mass orderings remain possible: normal ($\Delta m^2_{31} > 0$) and inverted ($\Delta m^2_{31} < 0$).

Flavour conversion has been observed for solar neutrinos, for reactor antineutrinos at baselines from $\mathcal{O}(1~\text{km})$ to $\mathcal{O}(100~\text{km})$, for atmospheric neutrinos and antineutrinos, and for accelerator neutrinos and antineutrinos at long baselines. Each type of experiment is sensitive to a different combination of oscillation parameters. A combined fit exploits this complementarity: it breaks degeneracies that individual data sets cannot resolve on their own, and so improves the precision of the parameter determination.

This work is part of our decades-long effort to perform such global fits to neutrino data. It updates our previous global analysis of neutrino oscillation data~\cite{deSalas:2020pgw} and reassesses the three-neutrino paradigm in light of recent experimental results. For recent global fits by independent groups, see Refs.~\cite{Capozzi:2025wyn,Esteban:2024eli}.
For each experiment, we specify the data sample used, outline how we simulate the signal and treat the main uncertainties, and state what has changed since our previous analysis~\cite{deSalas:2020pgw}. We always validate our implementation by checking that we reproduce the allowed regions published by the experimental collaborations.

Section~\ref{sec:expdata} describes the data sets included in this analysis: solar neutrino data; reactor antineutrino data from KamLAND, SNO+ and JUNO; the final results of the reactor experiments Daya Bay and RENO; atmospheric neutrino data from IceCube DeepCore and Super-Kamiokande; and our updated analyses of the long-baseline accelerator experiments NOvA, T2K and MINOS. Section~\ref{sec:results} presents the results of the combined analysis. Section~\ref{sec:summary} summarises our findings, and Table~\ref{tab:summary} lists the best-fit values and confidence intervals of the oscillation parameters.

\section{Experimental Data}
\label{sec:expdata}

In this section, we describe the experimental data included in the global fit and our analysis of each data set. The experiments are grouped by neutrino source, with one subsection per group: solar neutrinos, reactor antineutrinos, atmospheric neutrinos and long-baseline accelerator neutrinos.

\subsection{Solar and long-baseline reactor experiments}
\label{sec:solar_exps}

Solar neutrino experiments and the long- and medium-baseline reactor experiments KamLAND, SNO+ and JUNO are mainly sensitive to the solar mixing angle $\theta_{12}$ and the solar mass splitting $\Delta m^2_{21}$. They also depend on $\theta_{13}$ at subleading order.
Our analysis of solar neutrino data includes the total event rates measured by the radiochemical experiments Homestake~\cite{Cleveland:1998nv}, GALLEX/GNO~\cite{Kaether:2010ag} and SAGE~\cite{SAGE:2009eeu}. We also include the $^7$Be neutrino data from Borexino~\cite{Bellini:2011rx,Borexino:2013zhu}, the full data set from the three phases of the Sudbury Neutrino Observatory (SNO)~\cite{SNO:2011hxd}, and the zenith-angle and day–night spectral data from phases I–IV of Super-Kamiokande~\cite{Super-Kamiokande:2005wtt,Super-Kamiokande:2008ecj,Super-Kamiokande:2010tar,Super-Kamiokande:2023jbt}.

\begin{figure}[t!]
\centering
\includegraphics[width=\textwidth]{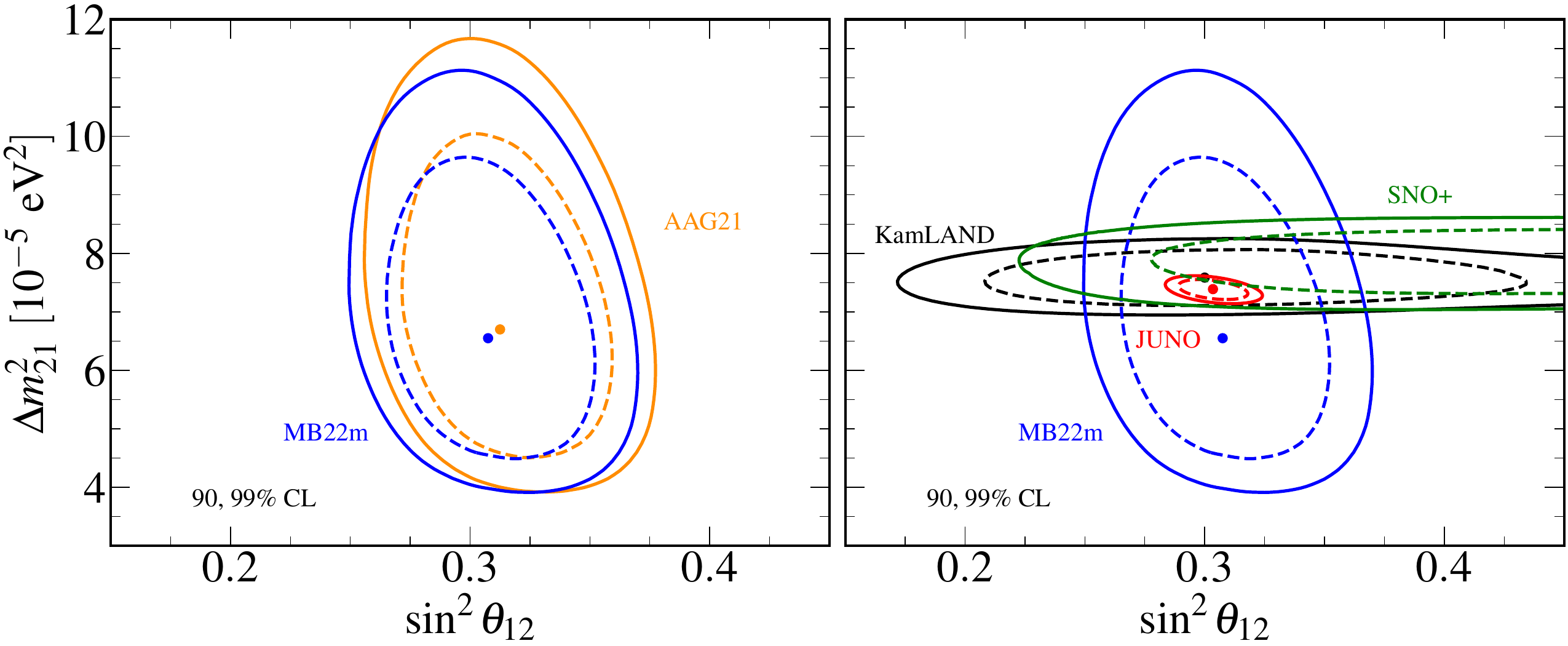}
\caption{
Allowed regions in the $(\sin^2\theta_{12}, \Delta m^2_{21})$ plane at 90\% (dashed) and 99\% (solid) confidence level (CL) for 2 degrees of freedom. Left: combined analysis of solar neutrino data with the MB22m (blue) and AAG21 (orange) standard solar models. Right: solar data with the MB22m model, compared with the reactor experiments KamLAND (black), SNO+ (green) and JUNO (red).
}
\label{fig:solar}
\end{figure}

Following Ref.~\cite{herrera_2023}, we consider two standard solar models that differ in their assumed chemical composition. The AAG21 model adopts the surface abundances of Ref.~\cite{Asplund:2021}, with a metal-to-hydrogen mass-fraction ratio $(Z/X)_\odot = 0.0187$, and represents low-metallicity models. The MB22m model adopts those of Ref.~\cite{Magg:2022}, with $(Z/X)_\odot = 0.0225$, and represents high-metallicity models. Low-metallicity models predict lower $^7$Be, $^8$B and CNO neutrino fluxes and agree worse with helioseismological data. High-metallicity models such as MB22m agree slightly better with both the measured neutrino fluxes and helioseismology. As the left panel of Fig.~\ref{fig:solar} shows, the two models give very similar constraints on $\Delta m^2_{21}$ and $\sin^2\theta_{12}$. We adopt MB22m, which better describes the solar data, as the reference model for the global fit.

The Kamioka Liquid Scintillator Antineutrino Detector (KamLAND) detects electron antineutrinos from Japanese nuclear power reactors at a flux-weighted average distance of about 180 km. As in our previous global fit~\cite{deSalas:2020pgw}, we include the KamLAND data corresponding to an exposure of $3.49\times10^{32}$ target-proton-years~\cite{KamLAND:2010fvi}.

The SNO+ liquid scintillator detector, located at SNOLAB in Sudbury, Ontario, contains 780 tonnes of linear alkylbenzene-based scintillator (LAB)~\cite{SNO:2025koj}. It detects electron antineutrinos from Canadian and US nuclear reactors at baselines of a few hundred kilometres. Data were taken with two scintillator compositions; in the second, adding a wavelength shifter increased the light yield by about 50\%. After selection cuts, the two data sets together contain 246 candidate events with prompt energies between 0.9 and 8~MeV. From these, the SNO+ Collaboration obtains $\Delta m^2_{21} = (7.93^{+0.21}_{-0.24})\times10^{-5}~\text{eV}^2$ and $\sin^2\theta_{12} = 0.505 \pm 0.134$. In our analysis, we use the $\Delta\chi^2$ table from this spectral analysis provided by the collaboration~\cite{SNO:2025chx}.

The Jiangmen Underground Neutrino Observatory (JUNO) is a 20~kton liquid scintillator detector located about 52.5~km from the Yangjiang and Taishan nuclear power plants. Yangjiang has six reactors with a thermal power of 2.9~GW each, and Taishan has two reactors with 4.6~GW each. In our simulation, we use the exact distances between the detector and each reactor, taken from Ref.~\cite{JUNO:2021vlw}. In 207.2 days of data taking, the JUNO Collaboration selected more than 8200 inverse beta decay candidates, from which it obtained $\sin^2\theta_{12} = 0.3036 \pm 0.0064$ and $\Delta m^2_{21} = (7.388 \pm 0.078)\times10^{-5}~\text{eV}^2$~\cite{JUNO:2026tap}. In our analysis, we fit the prompt energy spectrum, including systematic uncertainties on the signal and backgrounds taken from Refs.~\cite{JUNO:2021vlw,JUNO:2025gmd,JUNO:2026tap}. As the right panel of Fig.~\ref{fig:solar} shows, JUNO dominates the determination of $\Delta m^2_{21}$ and $\theta_{12}$ in the global fit.

\subsection{Short-baseline reactor experiments}
\label{sec:sbl_reacs}

For the short-baseline reactor experiments, we use the final data releases of Daya Bay and RENO. Both experiments detect electron antineutrinos from several reactor cores through inverse beta decay in gadolinium-doped liquid scintillator, with near and far detectors at baselines from a few hundred metres to about 2~km. Comparing the near and far detectors cancels most of the correlated uncertainties on the reactor flux and detection efficiency. This allows a precise determination of $\theta_{13}$ and of the effective mass splitting $|\Delta m^2_{ee}|$.

The Daya Bay experiment took data from December 2011 to December 2020, for a total of 3158 days. It detected electron antineutrinos from six reactors, each with a thermal power of 2.9~GW, at the Daya Bay and Ling Ao nuclear power plants. It used up to eight antineutrino detectors (ADs) in three experimental halls (EHs). The near halls, EH1 and EH2, are at baselines of about 0.3–1.3~km from the reactors, and the far hall, EH3, is at about 1.5–1.9~km. From the full data set, the Daya Bay Collaboration obtained $\sin^2 2\theta_{13} = 0.0851 \pm 0.0024$ and $\Delta m^2_{32} = (2.466 \pm 0.060)\times10^{-3}~\text{eV}^2$ for normal mass ordering, or $\Delta m^2_{32} = -(2.571 \pm 0.060)\times10^{-3}~\text{eV}^2$ for inverted ordering~\cite{DayaBay:2022orm}. Our previous global fit~\cite{deSalas:2020pgw} used the data set from 1958 days~\cite{DayaBay:2018yms}; the final data set reduces the uncertainties on both parameters. In our analysis, we account for the different detector configurations over the data-taking period, as well as the systematic uncertainties on the signal and backgrounds.

The Reactor Experiment for Neutrino Oscillation (RENO) had two identical detectors, near and far, each with a 16-ton target. It measured the rate and spectrum of electron antineutrinos from six reactor cores with a total thermal power of 16.8~GW. The flux-weighted baselines of the near and far detectors were 410.6~m and 1445.7~m, respectively.\footnote{In our simulation, we use the exact distances between each detector and each reactor given in Ref.~\cite{RENO:2010vlj}.} RENO took data from August 2011 to March 2023, for a total of 3800 live days. From the final data set, the RENO Collaboration obtained $\sin^2 2\theta_{13} = 0.0920^{+0.0044}_{-0.0042}\,(\text{stat}) \pm 0.0041\,(\text{syst})$ and $|\Delta m^2_{ee}| = [2.57^{+0.10}_{-0.11}\,(\text{stat}) \pm 0.05\,(\text{syst})]\times10^{-3}~\text{eV}^2$~\cite{RENO:2025wbu}, improving on its earlier results from 2900 days of data~\cite{Shin:2020mue}. In our analysis, we fit the far-to-near ratio of the measured prompt energy spectra, including the relevant systematic uncertainties.

\begin{figure}[t!]
\centering
\includegraphics[width=1\textwidth]{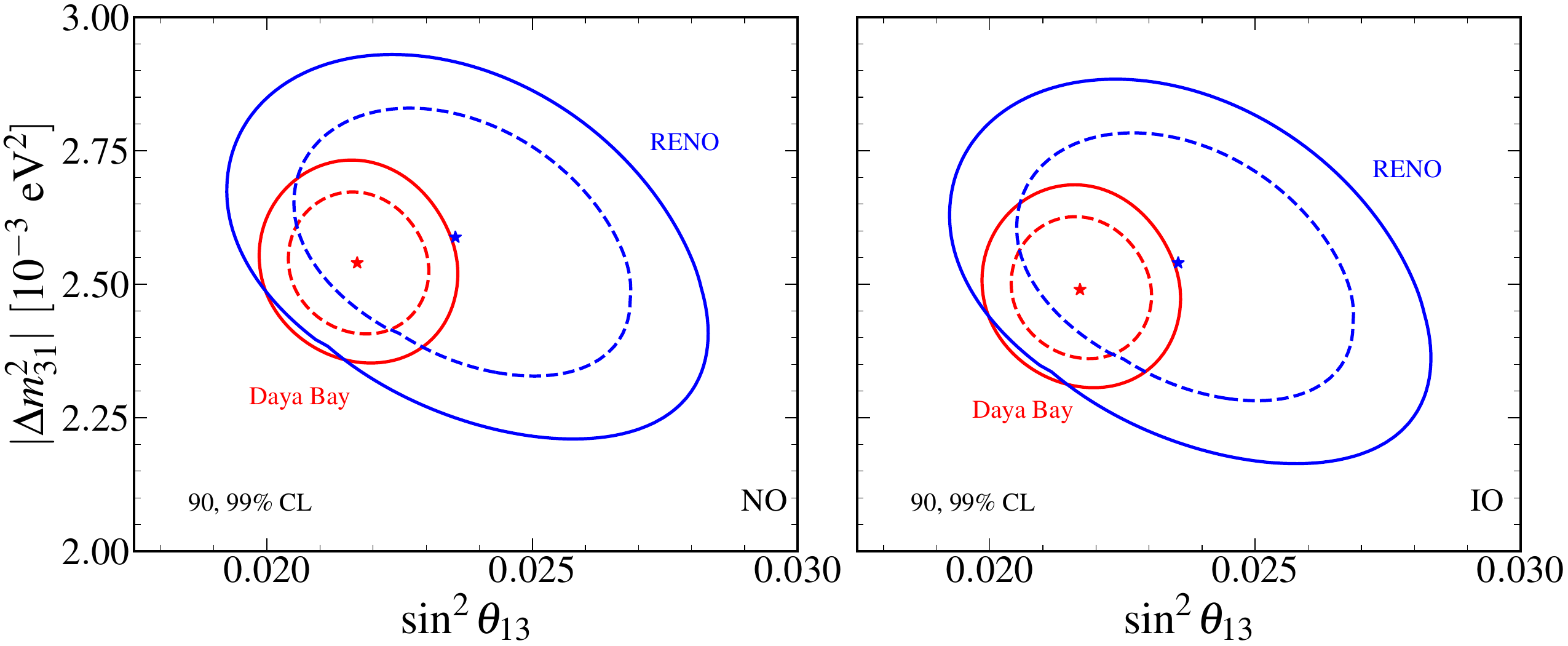}
\caption{Allowed regions in the $(\sin^2\theta_{13}, \Delta m^2_{31})$ plane from our analyses of Daya Bay (red) and RENO (blue) data, at 90\% (dashed) and 99\% (solid) CL for 2 degrees of freedom, for normal (left) and inverted mass ordering (right).}
\label{fig:reac}
\end{figure}

Figure~\ref{fig:reac} shows the allowed regions from our analyses of Daya Bay and RENO data for normal (left) and inverted mass ordering (right). The oscillation parameters determined from the Daya
Bay and RENO experiments now agree better than in our previous analysis~\cite{deSalas:2020pgw}.

\subsection{Atmospheric neutrino experiments}
\label{sec:sbl_atm}

Atmospheric neutrinos are produced in the decays of pions, kaons and muons created when cosmic rays interact in the Earth's upper atmosphere. The flux contains both electron and muon neutrinos and antineutrinos, with energies from the MeV to the TeV scale and baselines from about 10~km to the Earth's diameter, depending on the zenith angle. Atmospheric data are mainly sensitive to $\theta_{23}$ and $|\Delta m^2_{31}|$. Through matter effects in the Earth, they are also sensitive to the mass ordering, with a subleading dependence on $\delta$. In this work, we include data from Super-Kamiokande and IceCube DeepCore.

The Super-Kamiokande (SK) detector has collected atmospheric neutrino data in five data-taking phases (SK~I–V), for a total live time of 6511.3 days. The live time and photocoverage of each phase are given in Table~II of Ref.~\cite{Super-Kamiokande:2023ahc}. The latest SK analysis uses a fiducial volume expanded from the conventional 22.5~kton to 27.2~kton, which gives a total exposure of 484.2~kton$\cdot$yr. The selected events span energies from about 100~MeV to $\mathcal{O}(10~\text{TeV})$. The analysis uses the Honda atmospheric flux model~\cite{Honda:2015fha} and neutrino interaction models from \texttt{NEUT}~5.4.0. It includes 193 independent sources of systematic uncertainty as pull terms in a binned Poisson likelihood fit. With an external constraint on the reactor mixing parameter $\sin^2\theta_{13}$, SK disfavours inverted ordering relative to normal ordering at 92.3\% CL~\cite{Super-Kamiokande:2023ahc}.
Reproducing this analysis outside the collaboration is not feasible, given the large number of event samples and systematic uncertainties. Following the prescription suggested in Ref.~\cite{deSalas:2017kay}, we simply add to our global $\chi^2$ the latest official $\chi^2$ table released by the SK Collaboration~\cite{super_kamiokande_collaboration_2023_8401262}.

DeepCore is a densely instrumented subarray of the IceCube Neutrino Observatory at the South Pole. It is located in the lower central region of the IceCube detector. This compact configuration with closer string spacing and higher-efficiency photomultipliers lowers the energy threshold to a few GeV. This enables  DeepCore to measure atmospheric neutrino oscillations with high statistics in the 5–100~GeV range. Its latest data set, collected over 3387 days between 2012 and 2021, contains 150,257 events with reconstructed energies between 5 and 100~GeV~\cite{IceCubeCollaboration:2024ssx}. Convolutional neural networks reconstruct the neutrino energy, zenith angle, interaction vertex and particle identification (PID), while also rejecting the atmospheric muon background. The events are binned in reconstructed energy (10 logarithmically spaced bins from 5 to 100~GeV), in the cosine of the zenith angle (8 linear bins in $[-1, 0.04]$) and in PID (3 bins, from cascade-like to track-like). The oscillation parameters are extracted with a binned likelihood fit that includes systematic uncertainties on the detector's optical properties, the atmospheric neutrino flux and the neutrino interaction cross sections.
Since the data required to reproduce this analysis have not been made publicly available, we include in our global fit the $\chi^2$ table released by the IceCube Collaboration~\cite{IceCubeCollaboration:2024ssx,DVN/U20MMB}.

\subsection{Long-baseline accelerator experiments T2K, NOvA, and MINOS}
\label{sec:sbl_lbls}

\begin{figure}[t!]
\centering
\includegraphics[width=1\textwidth]{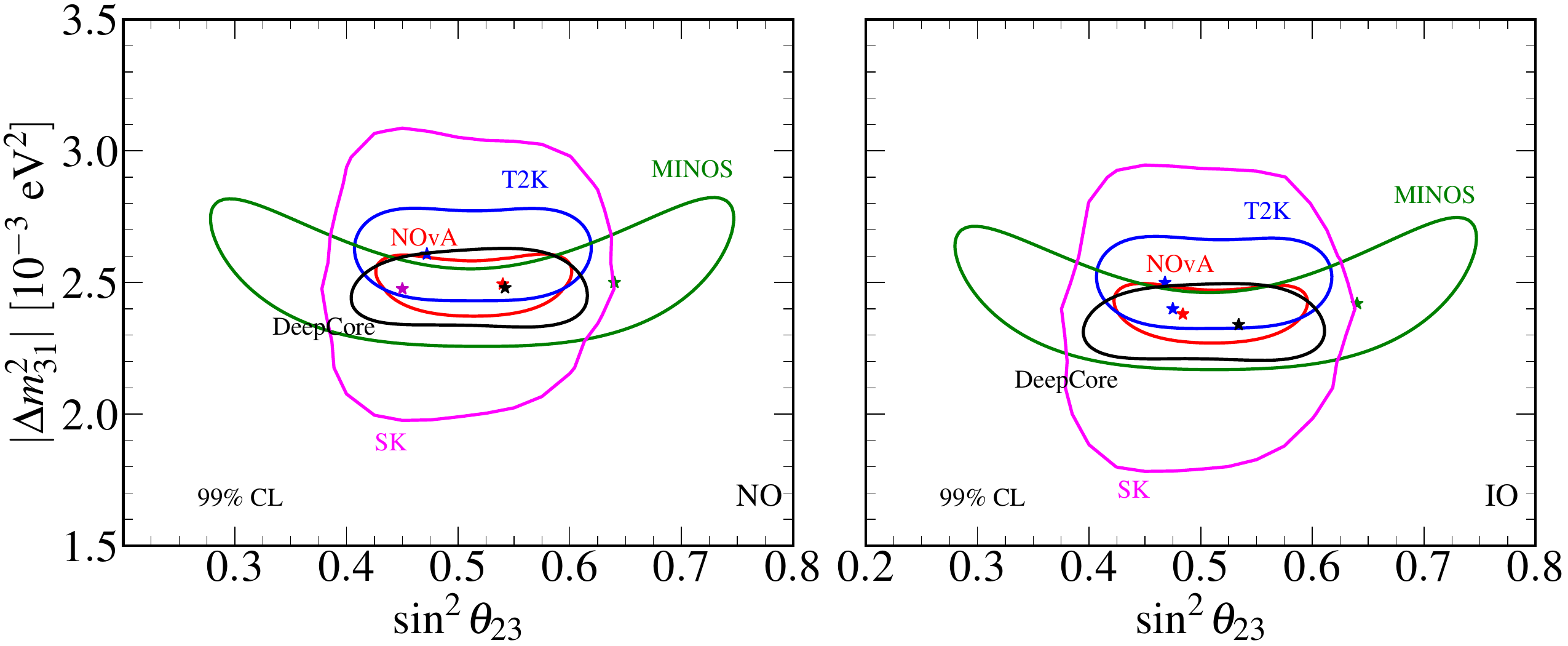}
\caption{Allowed regions at 99\% CL (2 degrees of freedom) in the $(\sin^2\theta_{23}, \Delta m^2_{31})$ plane from our analyses of the long-baseline accelerator experiments MINOS (green), T2K (blue) and NOvA (red), and of the atmospheric experiments Super-Kamiokande (magenta) and IceCube DeepCore (black). The left and right panels show normal and inverted mass ordering, respectively. Stars mark the best-fit point of each data set.}
\label{fig:atm}
\end{figure}

The Tokai-to-Kamioka (T2K) experiment sends a beam of muon neutrinos or muon antineutrinos from J-PARC to the Super-Kamiokande detector, 295~km away, which sits at an off-axis angle of $2.5^\circ$ (43.6~mrad)~\cite{T2K:2023smv}. The off-axis configuration produces a narrow-band beam peaked at $E_\nu \approx 0.6$~GeV, near the first oscillation maximum, and the polarity of the magnetic horns selects neutrino or antineutrino mode. A near-detector complex 280~m downstream of the graphite production target measures the unoscillated beam. The on-axis INGRID detector monitors the beam direction and intensity, and the magnetised off-axis ND280 tracker constrains the flux and interaction cross sections.

We analyse the T2K data from runs 1–11, with a total exposure of $3.77\times10^{21}$ protons on target (POT): $2.14\times10^{21}$~POT in the neutrino mode and $1.63\times10^{21}$~POT in the antineutrino mode~\cite{Mellet_T2K_thesis,T2K:2026fmj}. We simulate the expected event rates at the far detector with the General Long-Baseline Experiment Simulator (\texttt{GLoBES})~\cite{Huber:2004ka,Huber:2007ji}. For the unoscillated flux, we use the T2K Collaboration's predictions, which are tuned to hadron-production measurements by NA61/SHINE on a replica of the T2K target~\cite{NA61SHINE:2016nlf}. This tuning considerably reduces the flux uncertainty before the near-detector fit. We use the charged-current quasi-elastic cross sections distributed with \texttt{GLoBES}~\cite{Messier:1999kj,Paschos:2001np}. 
We model the far-detector energy resolution as a Gaussian whose width depends on the true neutrino energy.

Our \texttt{GLoBES} simulation includes the single-ring electron-like (1R$e$) and muon-like (1R$\mu$) samples, which are dominated by CCQE interactions, in both neutrino and antineutrino modes.
We do not include the two additional neutrino-mode samples that select charged-current single-pion ($\text{CC}1\pi^+$) events, 1R$e1de$ and 1R$\mu$1$\pi$, because of their relatively low statistical contribution.
For each sample, we apply bin-by-bin efficiencies in reconstructed energy, chosen so that our predicted spectra at T2K's best-fit oscillation parameters reproduce the collaboration's post-fit far-detector spectra.
For each of the four samples ($\nu_\mu$ and $\bar\nu_\mu$ disappearance, $\nu_e$ and $\bar\nu_e$ appearance), we take the background spectra from the T2K data release~\cite{Mellet_T2K_thesis,T2K:2026fmj} where available. Otherwise, we take them from Ref.~\cite{T2K:2021xwb}, scaled to match the present exposure.
We include systematic uncertainties as nuisance parameters with Gaussian pull terms in the $\chi^2$. Their widths are chosen to match the uncertainties on the far-detector predictions after the ND280 constraint, as reported by T2K.
These include overall normalisation parameters for signal and backgrounds independently for the neutrino and antineutrino appearance and disappearance channels.

The NuMI Off-axis $\nu_e$ Appearance (NOvA) experiment uses the NuMI muon neutrino or antineutrino beam at Fermilab, with a near detector about 1~km from the NuMI target and a far detector at Ash River, Minnesota, 810~km away. Both detectors are functionally identical tracking calorimeters made of liquid-scintillator cells, with masses of about 0.3~kton (near) and 14~kton (far). They sit 14.6~mrad off the beam axis, so they see a narrow-band beam peaked at $E_\nu \approx 1.8$~GeV, near the first oscillation maximum for this baseline. The longer baseline compared with T2K gives NOvA greater sensitivity to matter effects and hence to the mass ordering.
We analyse the NOvA data with exposures of $2.661\times10^{21}$~POT in neutrino mode and $1.250\times10^{21}$~POT in antineutrino mode at the far detector~\cite{NOvA:2025tmb}. As for T2K, we simulate the expected event rates with \texttt{GLoBES}, including the $\nu_\mu$ and $\bar\nu_\mu$ disappearance and $\nu_e$ and $\bar\nu_e$ appearance samples. We model the energy resolution with Gaussian smearing functions and tune bin-by-bin efficiencies so that our predicted spectra reproduce the collaboration's far-detector predictions. We include systematic uncertainties as nuisance parameters with Gaussian pull terms: normalisations for the signal and background of each sample and, for the disappearance samples, an energy-scale uncertainty.

MINOS and its continuation MINOS+ used two on-axis magnetised tracking calorimeters in the NuMI beam: a near detector at Fermilab, 1.04~km from the NuMI target, and a larger far detector 735~km away, in the Soudan Underground Laboratory in Minnesota. MINOS collected $10.56\times10^{20}$~POT in the low-energy $\nu_\mu$ beam configuration, with a spectrum peaked at about 3~GeV. MINOS+ collected $5.80\times10^{20}$~POT in the medium-energy configuration, peaked at about 7~GeV. For its search for light sterile neutrinos, the MINOS Collaboration publicly released the fitting code used in the analysis, which fits the charged-current (CC) $\nu_\mu$ and neutral-current (NC) samples of both detectors~\cite{MINOS:2017cae}. We use this code with the sterile-neutrino mass splitting and mixing angles set to zero, which reduces it to the three-neutrino case.

Figure~\ref{fig:atm} shows the allowed regions in the $(\sin^2\theta_{23}, \Delta m^2_{31})$ plane from the individual atmospheric and long-baseline accelerator data sets. One sees that all of them overlap at 99\% CL, and the precision on both parameters comes mainly from T2K, NOvA and IceCube DeepCore.

\section{Oscillation Results}
\label{sec:results}

Having described the individual data sets, we now present the results of combined analyses and of the global fit. In the text and figures, we use the following abbreviations: LBL for long-baseline accelerator experiments, ATM for atmospheric experiments and SBL for short-baseline reactor experiments. We discuss, in turn, the solar parameters $\Delta m^2_{21}$ and $\theta_{12}$ (Sec.~\ref{sec:solar}), the determination of $\theta_{13}$ and the octant of $\theta_{23}$ (Sec.~\ref{sec:atm_oct}), the CP phase $\delta$ (Sec.~\ref{sec:cp}), and the mass ordering and the determination of $|\Delta m^2_{31}|$ (Sec.~\ref{sec:mass_ord}).

\subsection{The solar sector}
\label{sec:solar}

\begin{figure}[b!]
\centering
\includegraphics[width=1\textwidth]{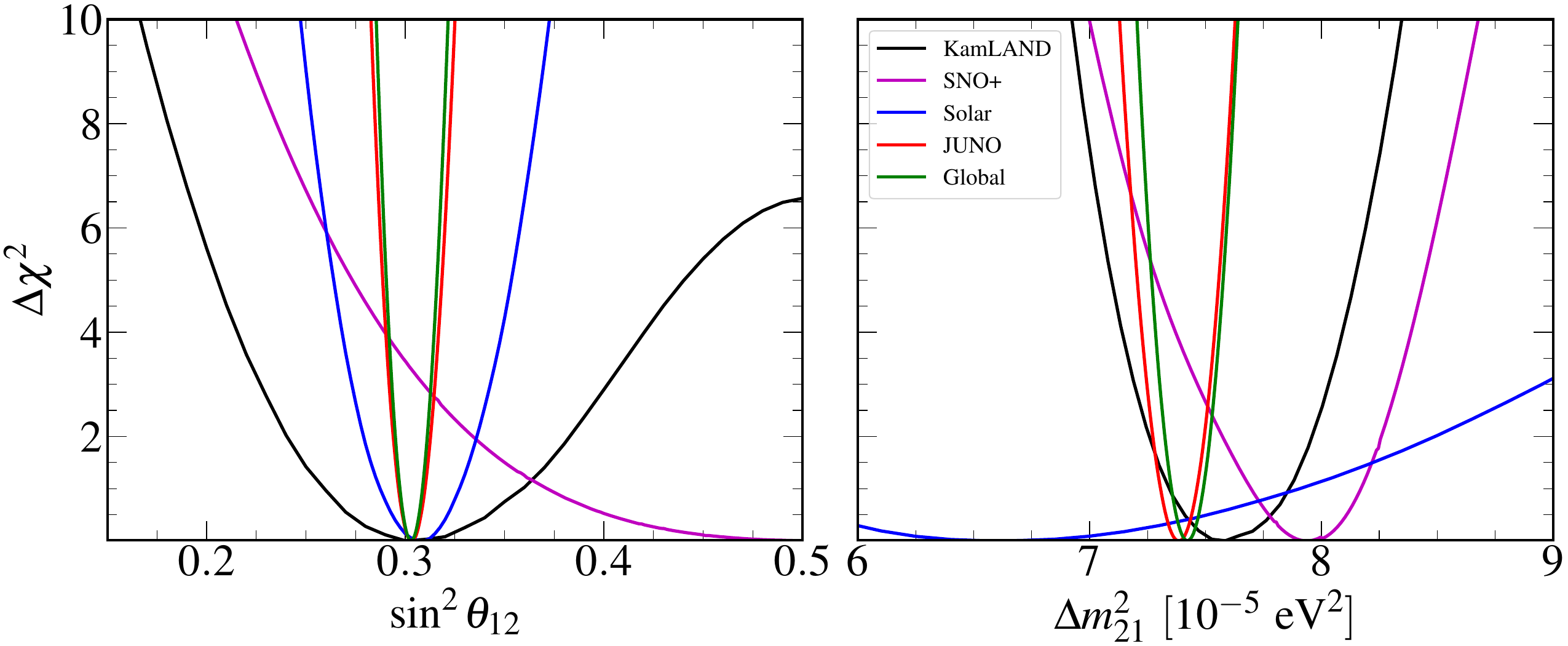}
\caption{
$\Delta\chi^2$ profiles of $\sin^2\theta_{12}$ (left) and $\Delta m^2_{21}$ (right) from KamLAND (black), SNO+ (magenta), JUNO (red), the combination of all solar data (blue) and the global fit (green). In each case, all other oscillation parameters are minimised over.
}
\label{fig:sol_profs}
\end{figure}

JUNO now dominates the determination of the solar parameters. Figure~\ref{fig:sol_profs} shows the $\Delta\chi^2$ profiles of $\sin^2\theta_{12}$ (left) and $\Delta m^2_{21}$ (right) from JUNO alone (red) and from the global fit (green). Adding the solar, KamLAND and SNO+ data, together with the short-baseline reactor data that fix $\theta_{13}$ (on which the JUNO analysis also depends), improves the precision on both parameters only modestly. JUNO alone cannot determine the octant of $\theta_{12}$, because the vacuum survival probability it measures is nearly symmetric under $\theta_{12} \to \pi/2 - \theta_{12}$. "Dark-side" solutions~ with $\sin^2\theta_{12} > 0.5$, which our figures do not show, are excluded only by solar neutrino data, through matter effects in the Sun.

In our previous analysis~\cite{deSalas:2020pgw}, based on earlier SK solar data~\cite{Super-Kamiokande:2005wtt,Super-Kamiokande:2008ecj,Super-Kamiokande:2010tar}, we found the long-standing tension of about $2\sigma$ between the values of $\Delta m^2_{21}$ preferred by solar data and by KamLAND. With the new SK data~\cite{Super-Kamiokande:2023jbt}, the solar best-fit value of $\Delta m^2_{21}$ moves to larger values. Meanwhile, the reactor best-fit value, now dominated by JUNO, lies slightly below the KamLAND-only value. The two best-fit values still differ, but the tension is reduced to about $1\sigma$, as the right panel of Fig.~\ref{fig:sol_profs} shows.

\subsection{The reactor and atmospheric mixing angles}
\label{sec:atm_oct}

\begin{figure}[h!]
\centering
\includegraphics[height=12cm,width=1\textwidth]{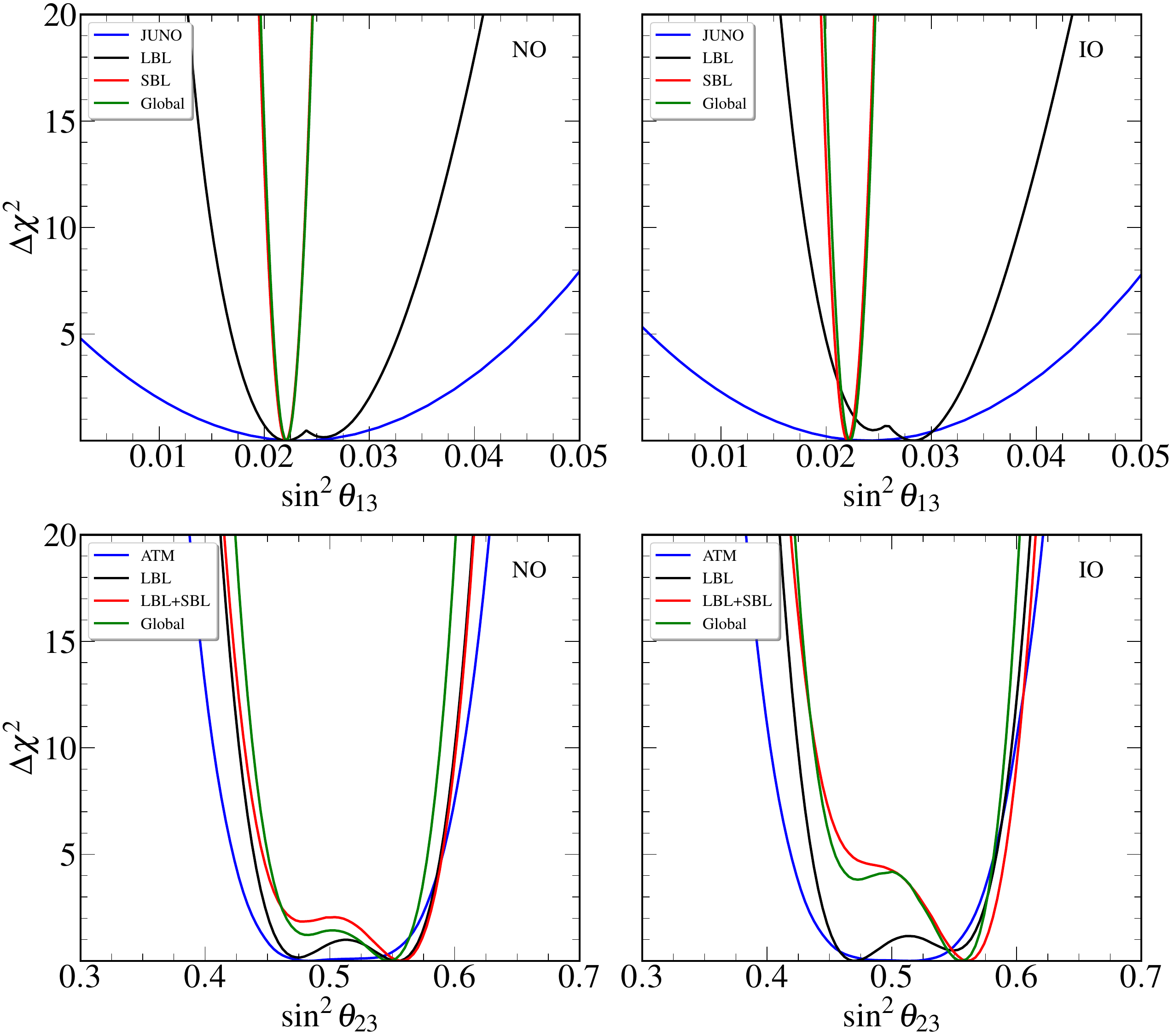}
\caption{
$\Delta\chi^2$ profiles of $\sin^2\theta_{13}$ (upper panels) and $\sin^2\theta_{23}$ (lower panels) for normal (left) and inverted ordering (right), for the data sets indicated in the legends. In each panel, $\Delta\chi^2$ is computed relative to the minimum for that ordering, so the offset between the orderings is not included. All other oscillation parameters are minimised over.}
\label{fig:chi2_profiles_sq13_sq23_exps}
\end{figure}

\begin{figure}[t!]
\centering
\includegraphics[width=1\textwidth]{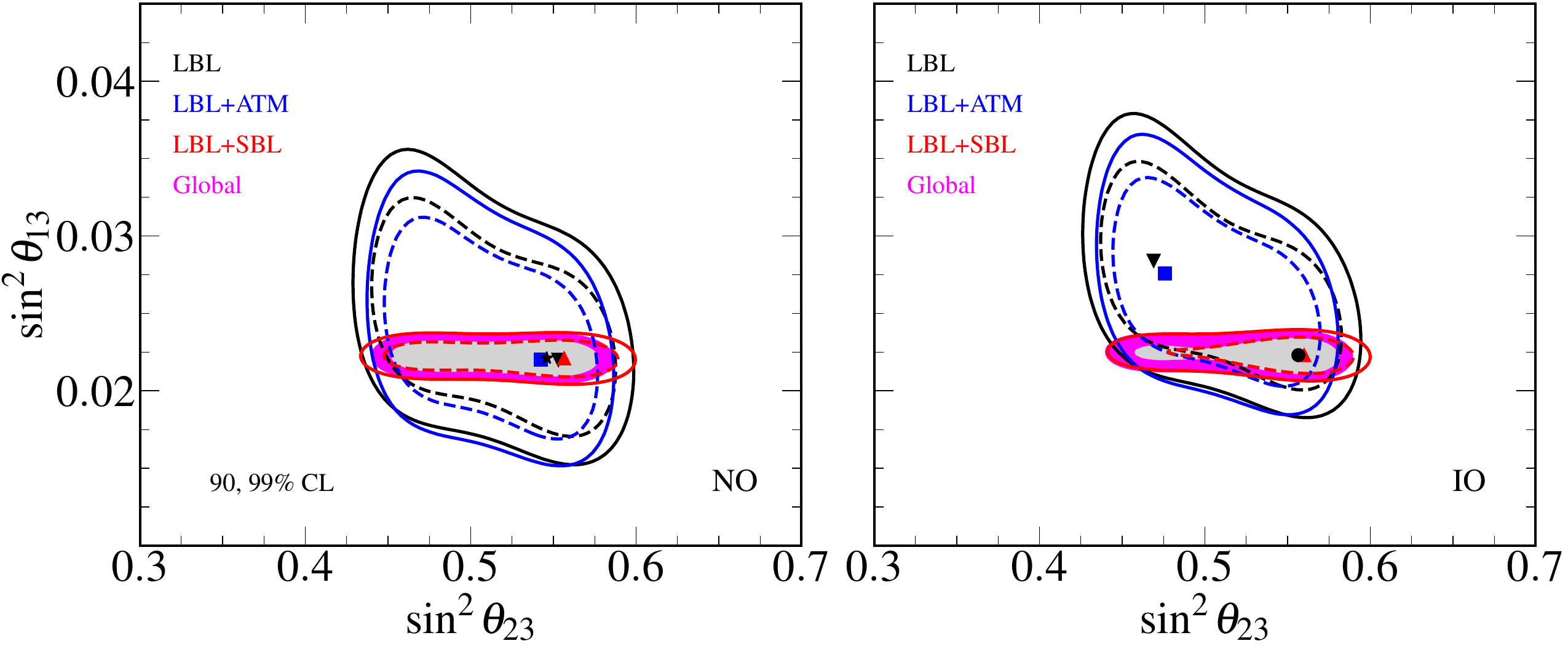}
\caption{
Allowed regions in the $(\sin^2\theta_{23}, \sin^2\theta_{13})$ plane at 90\% (dashed) and 99\% (solid) CL for 2 degrees of freedom, for normal (left) and inverted ordering (right). The regions are from LBL data (black), LBL+ATM (blue), LBL+SBL (red) and the global fit (shaded). The best-fit points are marked by a down-triangle (LBL), a square (LBL+ATM) and an up-triangle (LBL+SBL), and by a star (normal ordering) or a dot (inverted ordering) for the global fit.
}
\label{fig:sq23_sq13_exps}
\end{figure}

We now turn to the remaining mixing angles, $\theta_{13}$ and $\theta_{23}$, whose determination is shown in Figs.~\ref{fig:chi2_profiles_sq13_sq23_exps} and~\ref{fig:sq23_sq13_exps}. The upper panels of Fig.~\ref{fig:chi2_profiles_sq13_sq23_exps} show that, for both normal (left) and inverted mass ordering (right), $\sin^2\theta_{13}$ is determined almost entirely by the SBL reactor experiments. LBL data and JUNO add little, and atmospheric data are less sensitive still, so we do not show them.

The lower panels of Fig.~\ref{fig:chi2_profiles_sq13_sq23_exps} show the $\Delta\chi^2$ profiles of $\sin^2\theta_{23}$ for different data sets. At leading order, the $\nu_\mu$ and $\bar\nu_\mu$ disappearance probabilities measured by accelerator and atmospheric experiments depend on $\sin^2 2\theta_{23}$. These measurements are therefore largely insensitive to the octant of $\theta_{23}$, i.e., to whether $\sin^2\theta_{23}$ is below or above 0.5. The appearance channels break this degeneracy, because the leading term of the $\nu_\mu \to \nu_e$ probability is proportional to $\sin^2\theta_{23}\sin^2 2\theta_{13}$. This applies to the $\nu_e$ and $\bar\nu_e$ appearance samples of LBL experiments and, enhanced by matter effects in the Earth, to the electron-like events in atmospheric data. Since appearance data constrain the combination of $\theta_{23}$ and $\theta_{13}$, the precise reactor determination of $\theta_{13}$ is what turns them into a measurement of $\sin^2\theta_{23}$. Figure~\ref{fig:sq23_sq13_exps} shows the resulting correlation between the two angles in the LBL (black) and LBL+ATM (blue) analyses. First-octant solutions require slightly larger values of $\sin^2\theta_{13}$ than second-octant solutions to give the same appearance rate. The global fit places the best fit in the second octant for both orderings, with the first octant disfavoured at slightly more than $1\sigma$ for normal ordering and about $2\sigma$ for inverted ordering.

\subsection{CP violation}
\label{sec:cp}

\begin{figure}[t!]
\centering
\includegraphics[width=1\textwidth]{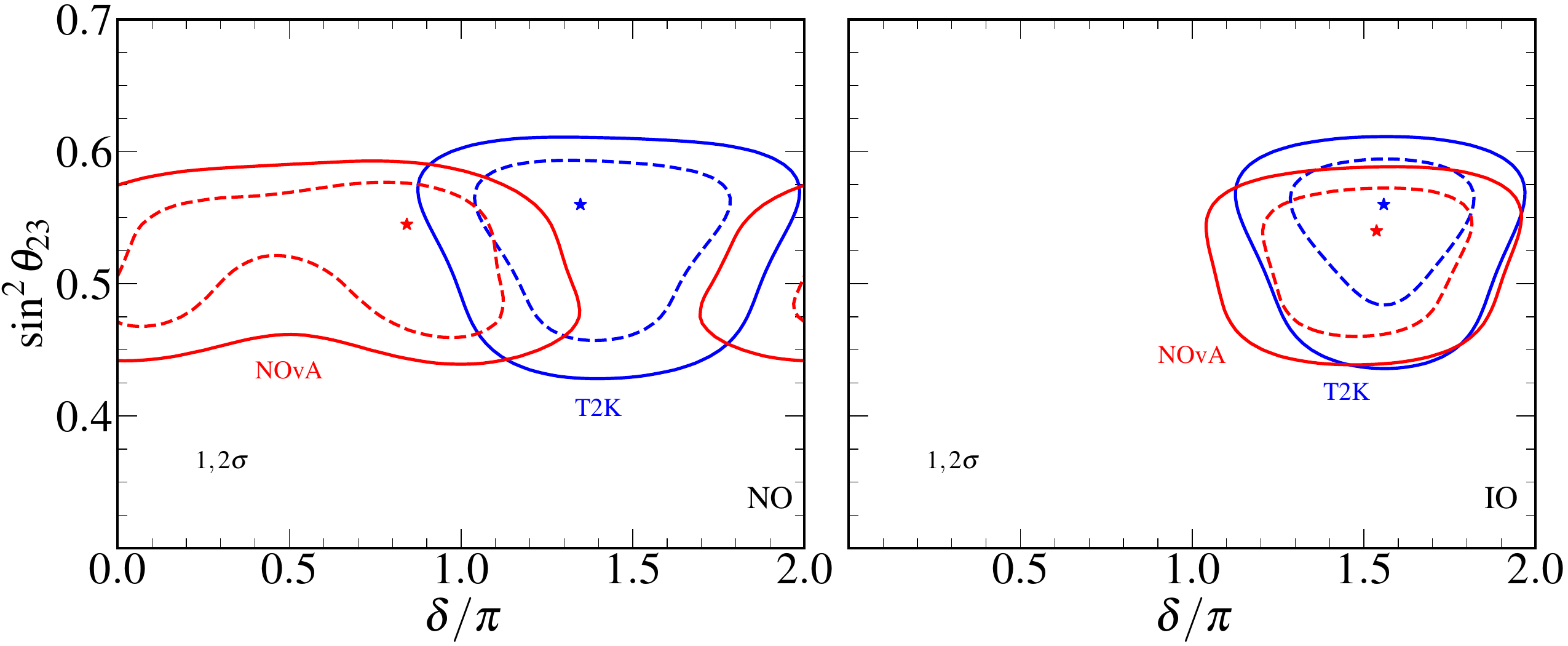}
\caption{
Allowed regions in the $(\delta, \sin^2\theta_{23})$ plane at $1\sigma$ (dashed) and $2\sigma$ (solid) for 2 degrees of freedom, from our analyses of T2K (blue) and NOvA (red) data, for normal (left) and inverted (right) ordering. Stars mark the best-fit point of each experiment. We minimise over $\Delta m^2_{31}$ and $\sin^2\theta_{13}$, with a prior on $\sin^2\theta_{13}$ from the SBL reactor experiments, and the regions in each panel are computed relative to the minimum for that ordering.
}
\label{fig:delta_t2K_nova}
\end{figure}

The sensitivity to the CP phase $\delta$ comes mainly from T2K and NOvA. As in our previous analysis~\cite{deSalas:2020pgw}, the two experiments prefer different values of $\delta$ for normal ordering. Figure~\ref{fig:delta_t2K_nova} shows this through their allowed regions at $1\sigma$ and $2\sigma$ (2 degrees of freedom) in the $(\delta, \sin^2\theta_{23})$ plane. These regions are obtained by minimising over $\Delta m^2_{31}$ and $\sin^2\theta_{13}$, with a prior on $\sin^2\theta_{13}$ from the SBL reactor experiments. For normal ordering, the regions of the two experiments overlap only partially, whereas for inverted ordering they favour similar regions. We discuss the consequences of this tension for the determination of $\delta$ below, and for the mass ordering in Sec.~\ref{sec:mass_ord}.

\begin{figure}[t!]
\centering
\includegraphics[width=1\textwidth]{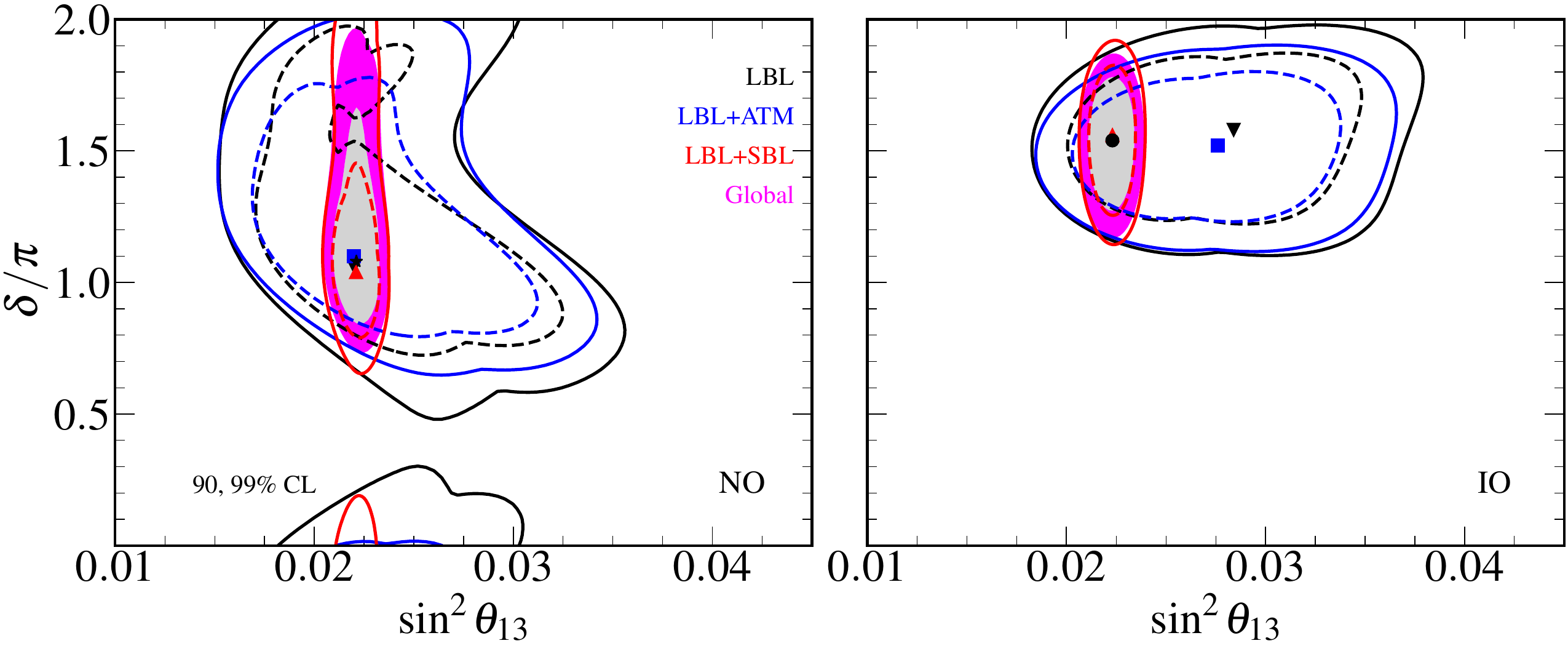}
\caption{ 
Allowed regions in the $(\sin^2\theta_{13}, \delta)$ plane at 90\% (dashed) and 99\% (solid) CL for 2 degrees of freedom, for normal (left) and inverted (right) ordering. The regions are from LBL data (black), LBL+ATM (blue), LBL+SBL (red) and the global fit (shaded). The best-fit points are marked by a down-triangle (LBL), a square (LBL+ATM) and an up-triangle (LBL+SBL), and by a star (normal ordering) or a dot (inverted ordering) for the global fit. In each panel, the regions are computed relative to the minimum for that ordering.
}
\label{fig:sq13_del_exps}
\end{figure}

Figure~\ref{fig:sq13_del_exps} shows the allowed regions in the $(\sin^2\theta_{13}, \delta)$ plane for several data combinations. The constraint on $\delta$ comes mainly from LBL data (black), with the addition of atmospheric data (LBL+ATM, blue) further reducing the allowed regions. The SBL reactor experiments have no direct sensitivity to $\delta$. However, the LBL appearance rates depend on both $\theta_{13}$ and $\delta$, so fixing $\theta_{13}$ with SBL data also tightens the constraint on $\delta$, as a comparison of the LBL (black) and LBL+SBL (red) regions shows for both orderings. In the global fit (shaded), the allowed regions are considerably smaller for inverted than for normal ordering. This reflects the better agreement between T2K and NOvA for inverted mass ordering.

\begin{figure}[t!]
\centering
\includegraphics[width=1\textwidth]{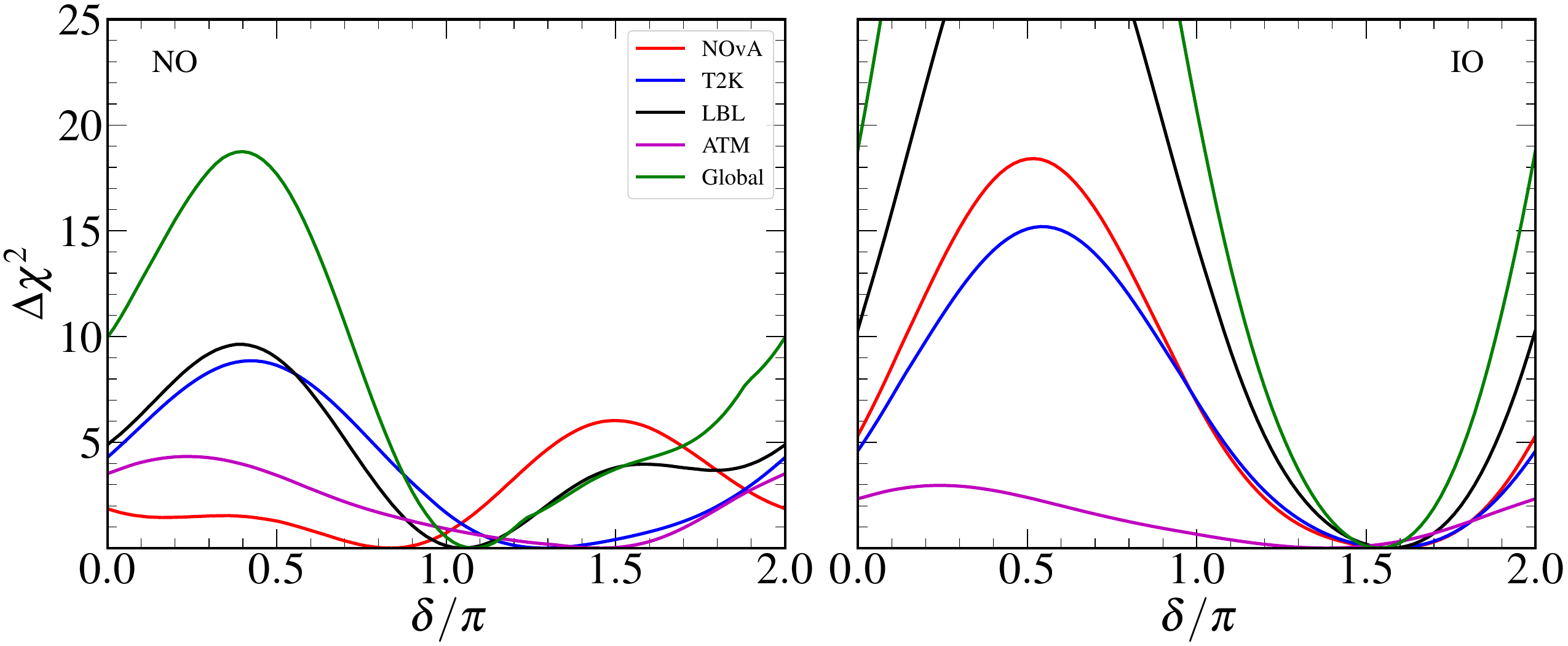}
\caption{The $\Delta\chi^2$ profiles for $\delta$ obtained from the analysis of NOvA (red), T2K (blue), all long-baseline data (black), all atmospheric data (magenta) and from the global fit (green) for normal (left panel) and inverted (right panel) ordering. The profiles are plotted with respect to the best-fit value for each mass ordering.}
\label{fig:delta_exps}
\end{figure}

Figure~\ref{fig:delta_exps} shows the $\Delta\chi^2$ profiles of $\delta$, minimised over all other oscillation parameters, for T2K (blue), NOvA (red), their combination (LBL, black), atmospheric data (magenta) and the global fit (green). Because the tension between T2K and NOvA appears only for normal ordering, the LBL combination determines $\delta$ more precisely for inverted ordering, as we saw in Fig.~\ref{fig:sq13_del_exps}. Atmospheric data are still only weakly constraining. For normal ordering, they agree better with T2K than with NOvA, and for inverted ordering, all data sets agree well.
For normal ordering, the global best fit is $\delta = 1.08\pi$, close to the CP-conserving value $\delta = \pi$. The other CP-conserving value, $\delta = 0$, is disfavoured at $3.2\sigma$. Of the values with maximal CP violation, $\delta = 0.5\pi$ is disfavoured at $4.2\sigma$ and $\delta = 1.5\pi$ at $1.9\sigma$. For inverted ordering, the best fit is $\delta = 1.54\pi$, close to maximal CP violation. Relative to this minimum, $\delta = 0.5\pi$ is disfavoured at $7.4\sigma$, and the CP-conserving values $\delta = 0$ and $\delta = \pi$ at $4.3\sigma$ and $4.6\sigma$, respectively. Hence, if the mass ordering is inverted, CP conservation is disfavoured at $4.3\sigma$.

\subsection{Neutrino mass ordering and $\Delta m_{31}^2$}
\label{sec:mass_ord}

We define $\Delta\chi^2_{\text{MO}} \equiv \chi^2_{\text{min,IO}} - \chi^2_{\text{min,NO}}$, so that positive (negative) values favour normal (inverted) mass ordering. The global fit gives $\Delta\chi^2_{\text{MO}} = 14.1$ in favour of normal ordering, a nominal significance of $3.8\sigma$. Several data sets contribute to this preference. Since $\Delta\chi^2$ values from different data sets are not additive, we discuss them in order as the data sets are combined.

Atmospheric data alone favour normal ordering: SK gives $\Delta\chi^2_{\text{MO}} = 5.3$, and the combination of SK and DeepCore gives $4.6$. The combination is slightly weaker because the two experiments agree better on $\sin^2\theta_{23}$ for inverted ordering. The LBL data slightly favour inverted ordering, with $\Delta\chi^2_{\text{MO}} = -2.9$, a consequence of the T2K–NOvA tension in $\delta$ for normal ordering (Fig.~\ref{fig:delta_exps}). Reactor experiments have little sensitivity to the ordering on their own, but they strongly affect the global preference through their determination of $|\Delta m^2_{31}|$.

\begin{figure}[t!]
\centering
\includegraphics[width=1\textwidth]{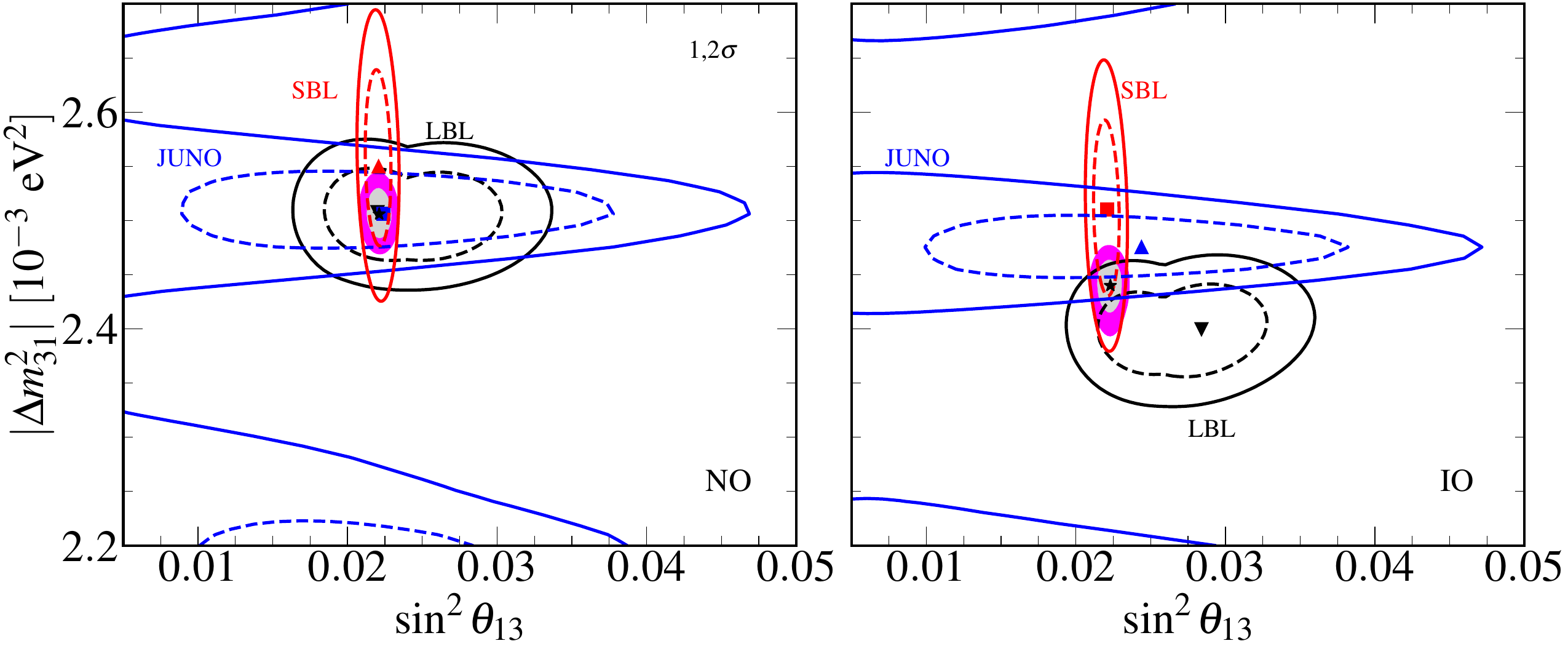}
\caption{Allowed regions at 1$\sigma$ (dashed) and 2$\sigma$ (solid) for 2 dof in the $\sin^2\theta_{13}-|\Delta m_{31}^2|$ plane from several dataset combinations: long-baseline accelerator experiments (black), short-baseline reactor data (red), and JUNO (blue).}
\label{fig:sq13_dm31_exps}
\end{figure}

\begin{figure}[t!]
\centering
\includegraphics[width=1\textwidth]{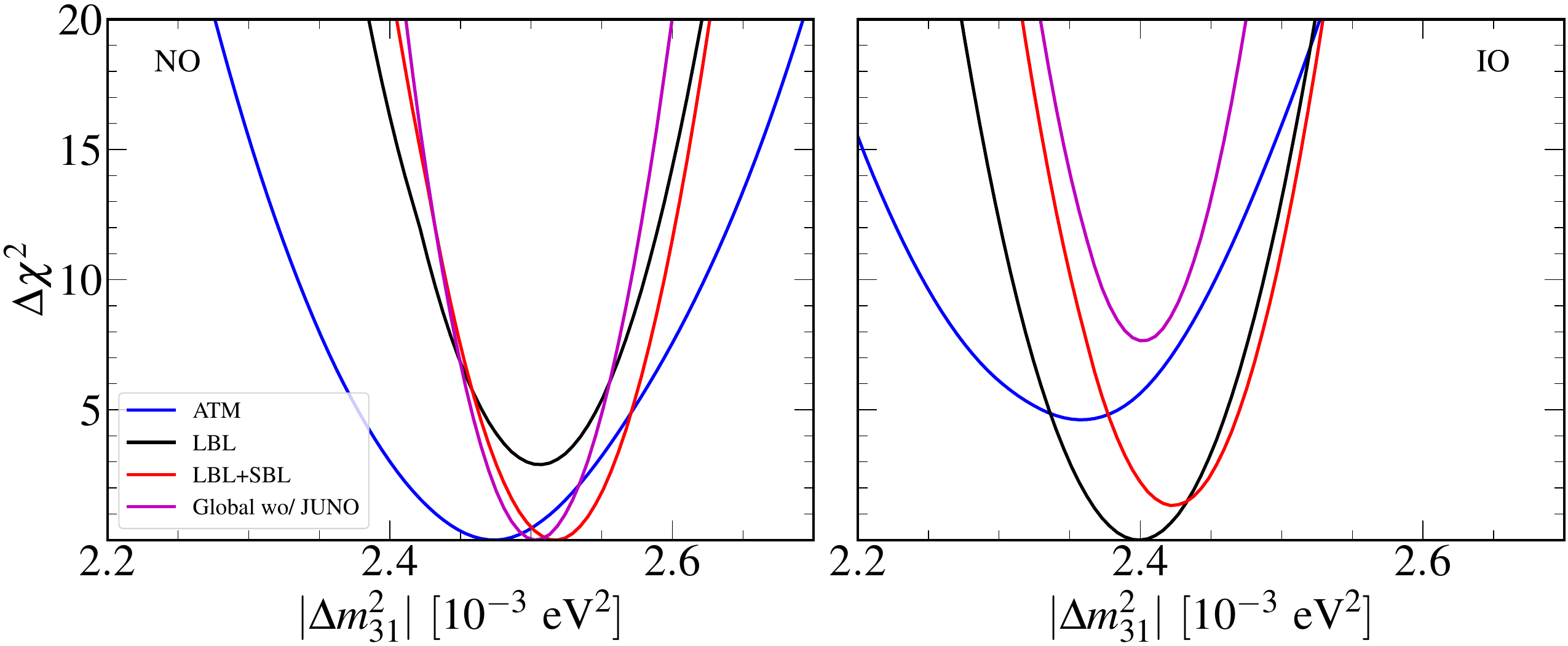}
\caption{The $\Delta\chi^2$ profiles for $|\Delta m_{31}^2|$ for ATM (blue), LBL (black), LBL+SBL (red), and the combination of all these (magenta) for normal (left panel) and inverted (right panel) ordering. The profiles are plotted with respect to the overall minimum of each analysis.}
\label{fig:chi2_profiles_dm31_exps_p1}
\end{figure}

Figure~\ref{fig:sq13_dm31_exps} shows the allowed regions in the $(\sin^2\theta_{13}, |\Delta m^2_{31}|)$ plane from LBL (black), SBL (red) and JUNO (blue) data. For normal ordering (left), the three determinations agree well. For inverted ordering (right), they do not: the LBL and SBL regions don't overlap even at $1\sigma$. This is because the effective mass splittings measured in $\nu_\mu$ disappearance (LBL) and $\bar\nu_e$ disappearance (reactors) are related to $|\Delta m^2_{31}|$ differently in the two orderings, so they can agree for one ordering and not the other. Combining LBL and SBL data gives $\Delta\chi^2_{\text{MO}} = 1.3$, and adding atmospheric data increases this to $7.7$. Figure~\ref{fig:chi2_profiles_dm31_exps_p1} shows the corresponding $\Delta\chi^2$ profiles of $|\Delta m^2_{31}|$.

\begin{figure}[t!]
\centering
\includegraphics[width=1\textwidth]{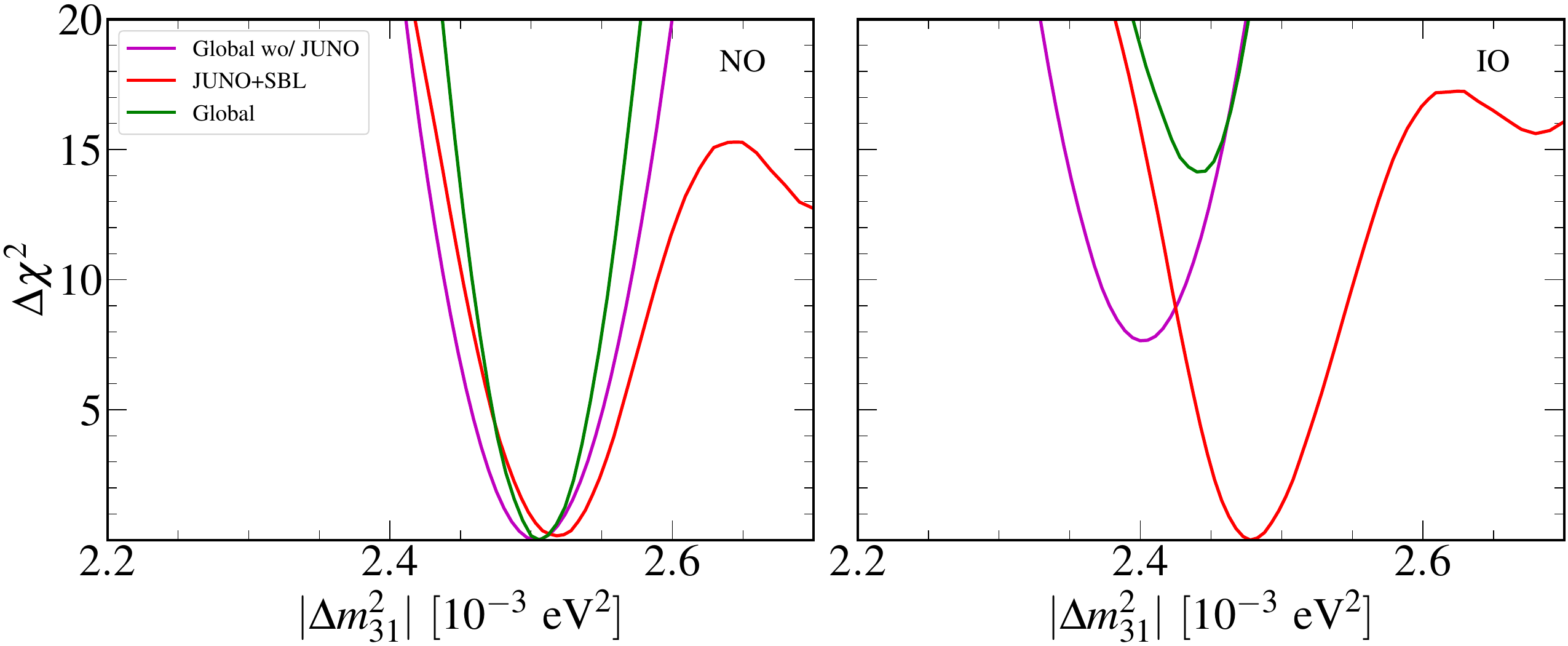}
\caption{The $\Delta\chi^2$ profiles for $|\Delta m_{31}^2|$ for ATM+LBL+SBL (magenta), JUNO+SBL (red) and for the global fit of all data (green) for normal (left panel) and inverted ordering (right panel). The profiles are plotted with respect to the overall minimum of each analysis.}
\label{fig:chi2_profiles_dm31_exps_p2}
\end{figure}

Figure~\ref{fig:chi2_profiles_dm31_exps_p2} shows the impact of JUNO. For normal ordering, the LBL+SBL+ATM profile (magenta, as in Fig.~\ref{fig:chi2_profiles_dm31_exps_p1}) agrees very well with the JUNO+SBL profile (red).\footnote{We combine JUNO with SBL data to remove the additional minima in $|\Delta m^2_{31}|$ that appear in the JUNO-only analysis, visible at the top and bottom of Fig.~\ref{fig:sq13_dm31_exps}.} For inverted ordering, the two profiles are in clear tension. As a result, the full combination gives $\Delta\chi^2_{\text{MO}} = 14.1$. Although JUNO alone allows several values of $|\Delta m^2_{31}|$, the combination with the other data selects a single one and improves the precision on $|\Delta m^2_{31}|$, as the comparison of the magenta and green curves shows.

\section{Summary of the global fit and conclusions}\label{sec:summary}

\begin{figure}[t!]
\centering
\includegraphics[width=1\textwidth]{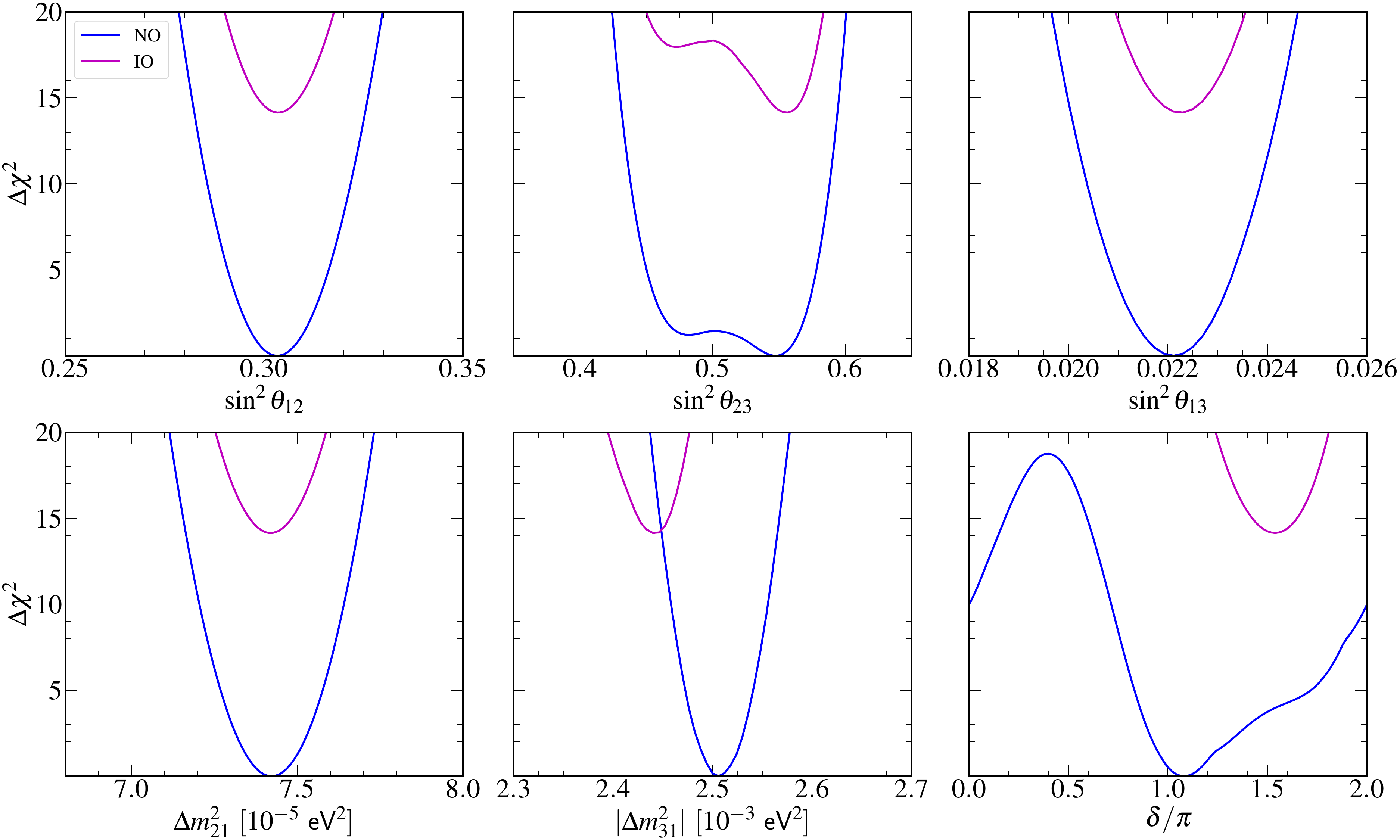}
\caption{Overall summary of neutrino oscillation parameter determinations. Blue and magenta lines correspond to normal and inverted ordering, respectively.}
\label{fig:chi2_profiles_2026}
\end{figure}

We have presented an updated frequentist global analysis of neutrino oscillation data in the three-neutrino framework, including the experimental results available as of December 2026. Figure~\ref{fig:chi2_profiles_2026} and Table~\ref{tab:summary} summarise our results for the six oscillation parameters, for both mass orderings. The precision on $\Delta m^2_{21}$, $\sin^2\theta_{12}$, $\sin^2\theta_{13}$ and $|\Delta m^2_{31}|$ has improved considerably since our previous analysis~\cite{deSalas:2020pgw}: their relative $1\sigma$ uncertainties have decreased from about 2.8\%, 3\%, 1.5\% and 1\% to 0.9\%, 1\%, 1.2\% and 0.6\%, respectively, for normal ordering. The gains on the solar parameters come mainly from JUNO, and those on $\theta_{13}$ from the final Daya Bay and RENO data.

JUNO now dominates the determination of $\Delta m^2_{21}$ and $\theta_{12}$ (Fig.~\ref{fig:solar}, right). The long-standing tension of about $2\sigma$ between the values of $\Delta m^2_{21}$ preferred by solar and reactor data is now reduced to about $1\sigma$. Two shifts contribute: the new SK solar data move the solar best-fit value to larger $\Delta m^2_{21}$, and JUNO moves the reactor best-fit value to smaller $\Delta m^2_{21}$.

We find a preference for the second octant of the atmospheric mixing angle (i.e., $\sin^2\theta_{23}>0.5$) for both neutrino mass orderings, as shown in Fig.~\ref{fig:sq23_sq13_exps}. First-octant solutions, however, remain allowed at slightly above the $1\sigma$ level for normal ordering and the $2\sigma$ level for inverted ordering.

The determination of the CP phase is driven primarily by the combination of LBL accelerator and SBL reactor data, with the latter contributing through their precise measurement of $\theta_{13}$. Atmospheric data provide an additional, albeit smaller, contribution, as shown in Fig.~\ref{fig:sq13_del_exps}.
At 90\% CL, our global fit disfavours a large fraction of the available parameter space for $\delta$, 76\% of the values in NO and 80\% of the values in IO. Even at 3$\sigma$ we exclude 39\% of the values in NO and 65\% of the values in IO, with respect to the minimum within each mass ordering.
For normal mass ordering, we find a best-fit value close to CP conservation ($\delta = 1.08\pi$), with maximal CP violation disfavoured at more than $1.9\sigma$. For inverted ordering, on the other hand, the best-fit value lies close to maximal CP violation ($\delta = 1.54\pi$), while CP conservation is disfavoured at more than $4.3\sigma$.

Our global fit shows a $3.8\sigma$ preference for normal mass ordering, a substantial increase compared with the $2.5\sigma$ preference found in our previous work~\cite{deSalas:2020pgw}. This preference is mainly driven by the better agreement among the different datasets in their determinations of $|\Delta m^2_{31}|$ for normal ordering, particularly following the inclusion of JUNO data, as illustrated in Figs.~\ref{fig:chi2_profiles_dm31_exps_p1} and~\ref{fig:chi2_profiles_dm31_exps_p2}.

\begin{table}[]
    \centering
    \renewcommand{\arraystretch}{1.4}
    \begin{tabular}{lccc}
         \hline Parameter & Best fit $\pm\,1\sigma$ & $2\sigma$ range & $3\sigma$ range  \\ \hline
         $\Delta m^2_{21}~[10^{-5}\rm eV^{2}]$& $7.42\pm 0.07$ & $7.29$-$7.56$ & $7.22$-$7.63$ \\[8pt]
         
         $|\Delta m^2_{31}|~[10^{-3} \rm eV^{2}]$ (NO)& $2.506^{+0.016}_{-0.014}$ & $2.476$-$2.537$ & $2.461$-$2.553$ \\
         $|\Delta m^2_{31}|~[10^{-3} \rm eV^{2}]$ (IO)& $2.440^{+0.017}_{-0.016}$ & $2.404$-$2.471$ & $2.379$-$2.484$ \\[8pt]
         
         $\sin^2\theta_{12}$& $0.3033^{+0.0057}_{-0.0056}$ & $0.2922$-$0.3149$ & $0.2866$-$0.3208$ \\
         $\theta_{12}/\degree$& $33.4\pm0.35$ & $32.72$-$34.13$ & $32.37$-$34.50$ \\[8pt]

         $\sin^2\theta_{23}$ (NO)& $0.546^{+0.017}_{-0.024}$ & $0.454$-$0.576$ & $0.440$-$0.587$ \\
         $\theta_{23}/\degree$ (NO)& $47.64^{+0.98}_{-1.35}$ & $42.35$-$49.35$ & $41.56$-$49.98$ \\
         $\sin^2\theta_{23}$ (IO)& $0.557^{+0.012}_{-0.017}$ & $0.465$-$0.485 \, \&\, 0.507$-$0.579$ & $0.440$-$0.589$ \\
         $\theta_{23}/\degree$ (IO)& $48.24^{+0.70}_{-0.96}$ & $42.98$-$44.12 \, \& \,45.39$-$49.56$ & $41.56$-$50.13$ \\[8pt]
         
         $\sin^2\theta_{13}$ (NO)& $0.02212^{+0.00054}_{-0.00055}$ & $0.02101$-$0.02320$ & $0.02046$-$0.02376$ \\
         $\theta_{13}/\degree$ (NO)& $8.55^{+0.10}_{-0.11}$ & $8.33$-$8.76$ & $8.22$-$8.87$ \\
         $\sin^2\theta_{13}$ (IO)& $0.02231^{+0.00048}_{-0.00060}$ & $0.02117$-$0.02333$ & $0.02063$-$0.02388$ \\
         $\theta_{13}/\degree$ (IO)& $8.59^{+0.09}_{-0.12}$ & $8.37$-$8.79$ & $8.26$-$8.89$ \\[8pt]

         $\delta/\pi$ (NO)& $1.08^{+0.12}_{-0.11}$ & $0.86$-$1.55$ & $0.74$-$1.96$ \\
         $\delta/\degree$ (NO)& $194^{+22}_{-20}$ & $155$-$278$ & $133$-$352$ \\
         $\delta/\pi$ (IO)& $1.54^{+0.12}_{-0.13}$ & $1.29$-$1.77$ & $1.17$-$1.87$ \\
         $\delta/\degree$ (IO)& $277^{+21}_{-23}$ & $232$-$318$ & $211$-$336$ \\
         \hline
    \end{tabular}
    \caption{Summary of the neutrino oscillation parameters as determined by this global fit, after including all datasets described in Sec.~\ref{sec:expdata}. The ranges quoted for normal and inverted ordering are determined with respect to the local minimum for that specific neutrino mass ordering.}
    \label{tab:summary}
\end{table}

\section*{Acknowledgments}
D.~V.~F. thanks UdeMedellin's Vicerrectoria de Investigación for partial financial support under the mobility call convocatoria 55 to visit the AHEP group, where this work started, and to M.~T\'{o}rtola for the invitation and partial financial support.
M.~T. and J.~W.~F.~V. acknowledge support by Spanish
grants PID2023-147306NB-I00 and CEX2023-001292-S (MCIU/AEI/10.13039/501100011033). 

\bibliographystyle{utphys}
\bibliography{bibliography}  

@article{deSalas:2017kay,
    author = "de Salas, P. F. and Forero, D. V. and Ternes, C. A. and Tortola, M. and Valle, J. W. F.",
    title = "{Status of neutrino oscillations 2018: 3$\sigma$ hint for normal mass ordering and improved CP sensitivity}",
    eprint = "1708.01186",
    archivePrefix = "arXiv",
    primaryClass = "hep-ph",
    doi = "10.1016/j.physletb.2018.06.019",
    journal = "Phys. Lett. B",
    volume = "782",
    pages = "633--640",
    year = "2018"
}

@article{Cleveland:1998nv,
    author = "Cleveland, B. T. and Daily, Timothy and Davis, Jr., Raymond and Distel, James R. and Lande, Kenneth and Lee, C. K. and Wildenhain, Paul S. and Ullman, Jack",
    title = "{Measurement of the solar electron neutrino flux with the Homestake chlorine detector}",
    doi = "10.1086/305343",
    journal = "Astrophys. J.",
    volume = "496",
    pages = "505--526",
    year = "1998"
}

@article{Kaether:2010ag,
    author = "Kaether, F. and Hampel, W. and Heusser, G. and Kiko, J. and Kirsten, T.",
    title = "{Reanalysis of the GALLEX solar neutrino flux and source experiments}",
    eprint = "1001.2731",
    archivePrefix = "arXiv",
    primaryClass = "hep-ex",
    doi = "10.1016/j.physletb.2010.01.030",
    journal = "Phys. Lett. B",
    volume = "685",
    pages = "47--54",
    year = "2010"
}

@article{SAGE:2009eeu,
    author = "Abdurashitov, J. N. and others",
    collaboration = "SAGE",
    title = "{Measurement of the solar neutrino capture rate with gallium metal. III: Results for the 2002--2007 data-taking period}",
    eprint = "0901.2200",
    archivePrefix = "arXiv",
    primaryClass = "nucl-ex",
    doi = "10.1103/PhysRevC.80.015807",
    journal = "Phys. Rev. C",
    volume = "80",
    pages = "015807",
    year = "2009"
}

@article{Bellini:2011rx,
    author = "Bellini, G. and others",
    title = "{Precision measurement of the 7Be solar neutrino interaction rate in Borexino}",
    eprint = "1104.1816",
    archivePrefix = "arXiv",
    primaryClass = "hep-ex",
    doi = "10.1103/PhysRevLett.107.141302",
    journal = "Phys. Rev. Lett.",
    volume = "107",
    pages = "141302",
    year = "2011"
}

@article{Borexino:2013zhu,
    author = "Bellini, G. and others",
    collaboration = "Borexino",
    title = "{Final results of Borexino Phase-I on low energy solar neutrino spectroscopy}",
    eprint = "1308.0443",
    archivePrefix = "arXiv",
    primaryClass = "hep-ex",
    doi = "10.1103/PhysRevD.89.112007",
    journal = "Phys. Rev. D",
    volume = "89",
    number = "11",
    pages = "112007",
    year = "2014"
}

@article{SNO:2011hxd,
    author = "Aharmim, B. and others",
    collaboration = "SNO",
    title = "{Combined Analysis of all Three Phases of Solar Neutrino Data from the Sudbury Neutrino Observatory}",
    eprint = "1109.0763",
    archivePrefix = "arXiv",
    primaryClass = "nucl-ex",
    doi = "10.1103/PhysRevC.88.025501",
    journal = "Phys. Rev. C",
    volume = "88",
    pages = "025501",
    year = "2013"
}

@article{Super-Kamiokande:2005wtt,
    author = "Hosaka, J. and others",
    collaboration = "Super-Kamiokande",
    title = "{Solar neutrino measurements in super-Kamiokande-I}",
    eprint = "hep-ex/0508053",
    archivePrefix = "arXiv",
    doi = "10.1103/PhysRevD.73.112001",
    journal = "Phys. Rev. D",
    volume = "73",
    pages = "112001",
    year = "2006"
}

@article{Super-Kamiokande:2008ecj,
    author = "Cravens, J. P. and others",
    collaboration = "Super-Kamiokande",
    title = "{Solar neutrino measurements in Super-Kamiokande-II}",
    eprint = "0803.4312",
    archivePrefix = "arXiv",
    primaryClass = "hep-ex",
    doi = "10.1103/PhysRevD.78.032002",
    journal = "Phys. Rev. D",
    volume = "78",
    pages = "032002",
    year = "2008"
}

@article{Super-Kamiokande:2010tar,
    author = "Abe, K. and others",
    collaboration = "Super-Kamiokande",
    title = "{Solar neutrino results in Super-Kamiokande-III}",
    eprint = "1010.0118",
    archivePrefix = "arXiv",
    primaryClass = "hep-ex",
    doi = "10.1103/PhysRevD.83.052010",
    journal = "Phys. Rev. D",
    volume = "83",
    pages = "052010",
    year = "2011"
}

@article{Super-Kamiokande:2023jbt,
    author = "Abe, K. and others",
    collaboration = "Super-Kamiokande",
    title = "{Solar neutrino measurements using the full data period of Super-Kamiokande-IV}",
    eprint = "2312.12907",
    archivePrefix = "arXiv",
    primaryClass = "hep-ex",
    reportNumber = "FERMILAB-PUB-24-1045-PPD",
    doi = "10.1103/PhysRevD.109.092001",
    journal = "Phys. Rev. D",
    volume = "109",
    number = "9",
    pages = "092001",
    year = "2024"
}

@Aarticle{Asplund:2021,
       author = {{Asplund}, M. and {Amarsi}, A.~M. and {Grevesse}, N.},
        title = "{The chemical make-up of the Sun: A 2020 vision}",
      journal = {
    Astronomy \& Astrophysics},
         year = 2021,
        month = sep,
       volume = {653},
          eid = {A141},
        pages = {A141},
          doi = {10.1051/0004-6361/202140445},
archivePrefix = {arXiv},
       eprint = {2105.01661},
 primaryClass = {astro-ph.SR}
}

@ARTICLE{Magg:2022,
       author = {{Magg}, Ekaterina and {Bergemann}, Maria and {Serenelli}, Aldo and {Bautista}, Manuel and {Plez}, Bertrand and {Heiter}, Ulrike and {Gerber}, Jeffrey M. and {Ludwig}, Hans-G{\"u}nter and {Basu}, Sarbani and {Ferguson}, Jason W. and {Gallego}, Helena Carvajal and {Gamrath}, S{\'e}bastien and {Palmeri}, Patrick and {Quinet}, Pascal},
        title = "{Observational constraints on the origin of the elements. IV. Standard composition of the Sun}",
      journal = {Astronomy \& Astrophysics},
         year = 2022,
        month = may,
       volume = {661},
          eid = {A140},
        pages = {A140},
          doi = {10.1051/0004-6361/202142971},
archivePrefix = {arXiv},
       eprint = {2203.02255},
 primaryClass = {astro-ph.SR}
}

@dataset{herrera_2023,
  author       = {Herrera, Yago and Serenelli, Aldo},
  title        = {Standard Solar Models B23 / SF-III},
  month        = nov,
  year         = 2023,
  publisher    = {Zenodo},
  version      = {v1.2},
  doi          = {10.5281/zenodo.10822316},
  url          = {https://doi.org/10.5281/zenodo.10822316},
}

@article{deSalas:2020pgw,
    author = "de Salas, P. F. and Forero, D. V. and Gariazzo, S. and Mart{\'\i}nez-Mirav{\'e}, P. and Mena, O. and Ternes, C. A. and T{\'o}rtola, M. and Valle, J. W. F.",
    title = "{2020 global reassessment of the neutrino oscillation picture}",
    eprint = "2006.11237",
    archivePrefix = "arXiv",
    primaryClass = "hep-ph",
    doi = "10.1007/JHEP02(2021)071",
    journal = "JHEP",
    volume = "02",
    pages = "071",
    year = "2021"
}

@article{SNO:2025koj,
    author = "Abreu, M. and others",
    collaboration = "SNO+",
    title = "{Measurement of Reactor Antineutrino Oscillation at SNO+}",
    eprint = "2505.04469",
    archivePrefix = "arXiv",
    primaryClass = "hep-ex",
    doi = "10.1103/gypt-lc9v",
    journal = "Phys. Rev. Lett.",
    volume = "135",
    number = "12",
    pages = "121801",
    year = "2025"
}

@article{SNO:2025chx,
    author = "Abreu, M. and others",
    collaboration = "SNO+",
    title = "{Measurement of reactor antineutrino oscillations with 1.46 ktonne-years of data at SNO+}",
    eprint = "2511.11856",
    archivePrefix = "arXiv",
    primaryClass = "hep-ex",
    month = "11",
    year = "2025"
}

@article{JUNO:2021vlw,
    author = "Abusleme, Angel and others",
    collaboration = "JUNO",
    title = "{JUNO physics and detector}",
    eprint = "2104.02565",
    archivePrefix = "arXiv",
    primaryClass = "hep-ex",
    doi = "10.1016/j.ppnp.2021.103927",
    journal = "Prog. Part. Nucl. Phys.",
    volume = "123",
    pages = "103927",
    year = "2022"
}

@article{JUNO:2025gmd,
    author = "Abusleme, Angel and others",
    collaboration = "JUNO",
    title = "{First measurement of reactor neutrino oscillations at JUNO}",
    eprint = "2511.14593",
    archivePrefix = "arXiv",
    primaryClass = "hep-ex",
    month = "11",
    year = "2025"
}

@article{JUNO:2026tap,
    author = "Adam, Thomas and others",
    collaboration = "JUNO",
    title = "{Measurement of Neutrino Oscillation Parameters at JUNO and Indication of the Neutrino Mass Ordering}",
    eprint = "2609.37895",
    archivePrefix = "arXiv",
    primaryClass = "hep-ex",
    month = "9",
    year = "2026"
}

@article{RENO:2025wbu,
    author = "Jeon, S. and others",
    collaboration = "RENO",
    title = "{Measurement of reactor antineutrino oscillation parameters using the full 3800-day dataset of the RENO experiment}",
    doi = "10.1103/dc6j-5ky6",
    journal = "Phys. Rev. D",
    volume = "111",
    number = "11",
    pages = "112006",
    year = "2025"
}

@article{Shin:2020mue,
    author = "Shin, Changdong",
    collaboration = "Reno",
    title = "{Recent Results from RENO}",
    doi = "10.22323/1.390.0177",
    journal = "PoS",
    volume = "ICHEP2020",
    pages = "177",
    year = "2021"
}

@article{RENO:2010vlj,
    author = "Ahn, J. K. and others",
    collaboration = "RENO",
    title = "{RENO: An Experiment for Neutrino Oscillation Parameter $\theta_{13}$ Using Reactor Neutrinos at Yonggwang}",
    eprint = "1003.1391",
    archivePrefix = "arXiv",
    primaryClass = "hep-ex",
    month = "3",
    year = "2010"
}

@article{DayaBay:2022orm,
    author = "An, F. P. and others",
    collaboration = "Daya Bay",
    title = "{Precision Measurement of Reactor Antineutrino Oscillation at Kilometer-Scale Baselines by Daya Bay}",
    eprint = "2211.14988",
    archivePrefix = "arXiv",
    primaryClass = "hep-ex",
    doi = "10.1103/PhysRevLett.130.161802",
    journal = "Phys. Rev. Lett.",
    volume = "130",
    number = "16",
    pages = "161802",
    year = "2023"
}

@article{DayaBay:2018yms,
    author = "Adey, D. and others",
    collaboration = "Daya Bay",
    title = "{Measurement of the Electron Antineutrino Oscillation with 1958 Days of Operation at Daya Bay}",
    eprint = "1809.02261",
    archivePrefix = "arXiv",
    primaryClass = "hep-ex",
    doi = "10.1103/PhysRevLett.121.241805",
    journal = "Phys. Rev. Lett.",
    volume = "121",
    number = "24",
    pages = "241805",
    year = "2018"
}

@article{KamLAND:2010fvi,
    author = "Gando, A. and others",
    collaboration = "KamLAND",
    title = "{Constraints on $\theta_{13}$ from A Three-Flavor Oscillation Analysis of Reactor Antineutrinos at KamLAND}",
    eprint = "1009.4771",
    archivePrefix = "arXiv",
    primaryClass = "hep-ex",
    doi = "10.1103/PhysRevD.83.052002",
    journal = "Phys. Rev. D",
    volume = "83",
    pages = "052002",
    year = "2011"
}

@article{NOvA:2025tmb,
    author = "Abubakar, S. and others",
    collaboration = "NOvA",
    title = "{Precision Measurement of Neutrino Oscillation Parameters with 10 Years of Data from the NOvA Experiment}",
    eprint = "2509.04361",
    archivePrefix = "arXiv",
    primaryClass = "hep-ex",
    reportNumber = "FERMILAB-PUB-25-0619-PPD",
    doi = "10.1103/x53y-2b86",
    journal = "Phys. Rev. Lett.",
    volume = "136",
    number = "1",
    pages = "011802",
    year = "2026"
}

@article{T2K:2026fmj,
    author = "Abe, K. and others",
    collaboration = "T2K",
    title = "{Updated T2K measurement of neutrino oscillation parameters with the first data from the Gadolinium-loaded far detector}",
    eprint = "2611.32106",
    archivePrefix = "arXiv",
    primaryClass = "hep-ex",
    month = "11",
    year = "2026"
}

@article{Super-Kamiokande:2023ahc,
    author = "Wester, T. and others",
    collaboration = "Super-Kamiokande",
    title = "{Atmospheric neutrino oscillation analysis with neutron tagging and an expanded fiducial volume in Super-Kamiokande I{\textendash}V}",
    eprint = "2311.05105",
    archivePrefix = "arXiv",
    primaryClass = "hep-ex",
    doi = "10.1103/PhysRevD.109.072014",
    journal = "Phys. Rev. D",
    volume = "109",
    number = "7",
    pages = "072014",
    year = "2024"
}

@article{IceCubeCollaboration:2024ssx,
    author = "Abbasi, R. and others",
    collaboration = "(IceCube Collaboration){\ensuremath{\parallel}}, IceCube",
    title = "{Measurement of Atmospheric Neutrino Oscillation Parameters Using Convolutional Neural Networks with 9.3 Years of Data in IceCube DeepCore}",
    eprint = "2405.02163",
    archivePrefix = "arXiv",
    primaryClass = "hep-ex",
    doi = "10.1103/PhysRevLett.134.091801",
    journal = "Phys. Rev. Lett.",
    volume = "134",
    number = "9",
    pages = "091801",
    year = "2025"
}

@article{T2K:2023smv,
    author = "Abe, K. and others",
    collaboration = "T2K",
    title = "{Measurements of neutrino oscillation parameters from the T2K experiment using $3.6\times 10^{21}$ protons on target}",
    eprint = "2303.03222",
    archivePrefix = "arXiv",
    primaryClass = "hep-ex",
    doi = "10.1140/epjc/s10052-023-11819-x",
    journal = "Eur. Phys. J. C",
    volume = "83",
    number = "9",
    pages = "782",
    year = "2023"
}

@article{Huber:2004ka,
    author = "Huber, Patrick and Lindner, M. and Winter, W.",
    title = "{Simulation of long-baseline neutrino oscillation experiments with GLoBES (General Long Baseline Experiment Simulator)}",
    eprint = "hep-ph/0407333",
    archivePrefix = "arXiv",
    reportNumber = "TUM-HEP-553-04",
    doi = "10.1016/j.cpc.2005.01.003",
    journal = "Comput. Phys. Commun.",
    volume = "167",
    pages = "195",
    year = "2005"
}

@article{Huber:2007ji,
    author = "Huber, Patrick and Kopp, Joachim and Lindner, Manfred and Rolinec, Mark and Winter, Walter",
    title = "{New features in the simulation of neutrino oscillation experiments with GLoBES 3.0: General Long Baseline Experiment Simulator}",
    eprint = "hep-ph/0701187",
    archivePrefix = "arXiv",
    reportNumber = "TUM-HEP-656-07",
    doi = "10.1016/j.cpc.2007.05.004",
    journal = "Comput. Phys. Commun.",
    volume = "177",
    pages = "432--438",
    year = "2007"
}

@article{NA61SHINE:2016nlf,
    author = "Abgrall, N. and others",
    collaboration = "NA61/SHINE",
    title = "{Measurements of $\pi ^\pm $ differential yields from the surface of the T2K replica target for incoming 31 GeV/c protons with the NA61/SHINE spectrometer at the CERN SPS}",
    eprint = "1603.06774",
    archivePrefix = "arXiv",
    primaryClass = "hep-ex",
    reportNumber = "CERN-EP-2016-057",
    doi = "10.1140/epjc/s10052-016-4440-y",
    journal = "Eur. Phys. J. C",
    volume = "76",
    number = "11",
    pages = "617",
    year = "2016"
}

@article{Honda:2015fha,
    author = "Honda, M. and Sajjad Athar, M. and Kajita, T. and Kasahara, K. and Midorikawa, S.",
    title = "{Atmospheric neutrino flux calculation using the NRLMSISE-00 atmospheric model}",
    eprint = "1502.03916",
    archivePrefix = "arXiv",
    primaryClass = "astro-ph.HE",
    doi = "10.1103/PhysRevD.92.023004",
    journal = "Phys. Rev. D",
    volume = "92",
    number = "2",
    pages = "023004",
    year = "2015"
}

@dataset{super_kamiokande_collaboration_2023_8401262,
  author       = {Super-Kamiokande Collaboration},
  title        = {Data release: Atmospheric neutrino oscillation
                   analysis with neutron tagging and an expanded
                   fiducial volume in Super-Kamiokande I-V
                  },
  month        = oct,
  year         = 2023,
  publisher    = {Zenodo},
  doi          = {10.5281/zenodo.8401262},
  url          = {https://doi.org/10.5281/zenodo.8401262},
}

@data{DVN/U20MMB,
  author    = {{IceCube Collaboration}},
  title     = {IceCube DeepCore atmospheric neutrino oscillation dataset},
  year      = {2024},
  publisher = {Harvard Dataverse},
  doi       = {10.7910/DVN/U20MMB},
  url       = {https://doi.org/10.7910/DVN/U20MMB}
}

@article{Capozzi:2025wyn,
    author = "Capozzi, Francesco and Giar{\`e}, William and Lisi, Eligio and Marrone, Antonio and Melchiorri, Alessandro and Palazzo, Antonio",
    title = "{Neutrino masses and mixing: Entering the era of subpercent precision}",
    eprint = "2503.07752",
    archivePrefix = "arXiv",
    primaryClass = "hep-ph",
    doi = "10.1103/PhysRevD.111.093006",
    journal = "Phys. Rev. D",
    volume = "111",
    number = "9",
    pages = "093006",
    year = "2025"
}

@article{Esteban:2024eli,
    author = "Esteban, Ivan and Gonzalez-Garcia, M. C. and Maltoni, Michele and Martinez-Soler, Ivan and Pinheiro, Jo{\~a}o Paulo and Schwetz, Thomas",
    title = "{NuFit-6.0: updated global analysis of three-flavor neutrino oscillations}",
    eprint = "2410.05380",
    archivePrefix = "arXiv",
    primaryClass = "hep-ph",
    reportNumber = "IFT-UAM/CSIC-24-140, YITP-SB-2024-24, IPPP/24/64, IPPP/24/64, IFT-UAM/CSIC-24-140, YITP-SB-2024-24",
    doi = "10.1007/JHEP12(2024)216",
    journal = "JHEP",
    volume = "12",
    pages = "216",
    year = "2024"
}

@article{MINOS:2017cae,
    author = "Adamson, P. and others",
    collaboration = "MINOS+",
    title = "{Search for sterile neutrinos in MINOS and MINOS+ using a two-detector fit}",
    eprint = "1710.06488",
    archivePrefix = "arXiv",
    primaryClass = "hep-ex",
    reportNumber = "FERMILAB-PUB-17-430-ND",
    doi = "10.1103/PhysRevLett.122.091803",
    journal = "Phys. Rev. Lett.",
    volume = "122",
    number = "9",
    pages = "091803",
    year = "2019"
}

@article{T2K:2021xwb,
    author = "Abe, K. and others",
    collaboration = "T2K",
    title = "{Improved constraints on neutrino mixing from the T2K experiment with $\mathbf{3.13\times10^{21}}$ protons on target}",
    eprint = "2101.03779",
    archivePrefix = "arXiv",
    primaryClass = "hep-ex",
    doi = "10.1103/PhysRevD.103.112008",
    journal = "Phys. Rev. D",
    volume = "103",
    number = "11",
    pages = "112008",
    year = "2021"
}

@phdthesis{Mellet_T2K_thesis,
    author = "Mellet, Lucile",
    title = "{From T2K to Hyper-Kamiokande: neutrino oscillation
              analysis and preparation of the time synchronization system}",
    school = "Sorbonne Universit{\'e}",
    year = "2023",
    address = "Paris, France",
    url = "https://theses.hal.science/tel-04284182"
}

@phdthesis{Messier:1999kj,
    author = "Messier, Mark D.",
    title = "{Evidence for neutrino mass from observations of atmospheric neutrinos with Super-Kamiokande}",
    reportNumber = "UMI-99-23965",
    school = "Boston U.",
    year = "1999"
}

@article{Paschos:2001np,
    author = "Paschos, E. A. and Yu, J. Y.",
    title = "{Neutrino interactions in oscillation experiments}",
    eprint = "hep-ph/0107261",
    archivePrefix = "arXiv",
    reportNumber = "DO-TH-01-08",
    doi = "10.1103/PhysRevD.65.033002",
    journal = "Phys. Rev. D",
    volume = "65",
    pages = "033002",
    year = "2002"
}
\end{document}